\documentclass[11pt,a4paper]{article}
\pdfoutput=1
\usepackage[utf8]{inputenc}
\usepackage{jheppub}
\hypersetup{unicode=true,bookmarksopen=true}

\usepackage{mathtools}
\usepackage{lmodern}
\usepackage[T1]{fontenc}
\usepackage{bbm}
\usepackage{xcolor}
\DeclareMathAlphabet{\mathbfi}{OML}{cmm}{b}{it}

\let\originalleft\left
\let\originalright\right
\renewcommand{\left}{\mathopen{}\mathclose\bgroup\originalleft}
\renewcommand{\right}{\aftergroup\egroup\originalright}

\makeatletter
\usepackage{alphalph}

\newenvironment{equations}[1][]{\subequations\ifx\relax#1\relax\else\label{#1}\fi\align\ignorespaces}{\endalign\ignorespacesafterend\endsubequations}
\def\@spliteq#1{\begin{equation}\begin{split}#1\end{split}\end{equation}}
\def\splitequation{\collect@body\@spliteq}

\makeatother

\renewcommand{\vec}[1]{{\ifnum9<1#1\mathbf{#1}\else\ifcat\noexpand#1\relax\boldsymbol{#1}\else\mathbfi{#1}\fi\fi}}
\newcommand{\mathe}{\mathrm{e}}
\newcommand{\mathi}{\mathrm{i}}
\let\oldre\Re
\let\oldim\Im
\renewcommand{\Re}{\oldre\mathfrak{e}\,}
\renewcommand{\Im}{\oldim\mathfrak{m}\,}
\newcommand{\total}{\mathop{}\!\mathrm{d}}
\newcommand{\laplace}{\mathop{}\!\bigtriangleup}
\newcommand{\abs}[1]{{\left\lvert{#1}\right\rvert}}
\newcommand{\sgn}{\operatorname{sgn}}

\newcommand{\eqend}[1]{\,#1}
\newcommand{\bigo}[1]{\mathcal{O}\left({#1}\right)}

\allowdisplaybreaks

\begin{document}

\title{Localized gravity on a 4D de Sitter brane-world and the gauge/gravity duality}
\author[1,2]{Miguel Fr\'ias P\'erez,}
\author[3]{Markus B. Fr{\"o}b,}
\author[4]{Jaume Garriga,}
\author[4,5]{Ignasi Lloveras,}
\author[4]{and Enric Verdaguer}

\affiliation[1]{Technical University of Munich, TUM School of Natural Sciences, Physics Department, 85748 Garching, Germany}
\affiliation[2]{Max-Planck-Institut f{\"u}r Quantenoptik, Hans-Kopfermann-Straße 1, D-85748 Garching, Germany}
\affiliation[3]{Department Mathematik, Friedrich-Alexander-Universit\"at\\Erlangen-Nuremberg, Cauerstra{\ss}e 11, 91058 Erlangen, Germany}
\affiliation[4]{Departament de Física Quàntica i Astrofísica, Institut de Ciències del Cosmos (ICC),\\ Universitat de Barcelona (UB), C/ Martí i Franquès 1, 08028 Barcelona, Spain}
\affiliation[5]{Instituto de Física Te\'orica, C/ Nicol\'as Cabrera 13-15, Universidad Autónoma de Madrid, Cantoblanco 28049, Madrid, Spain}

\emailAdd{miguel.frias@mpq.mpg.de}
\emailAdd{markus.froeb@fau.de}
\emailAdd{jgarriga@fqa.ub.edu}
\emailAdd{iglloverasm@gmail.com}
\emailAdd{enric.verdaguer@ub.edu}

\abstract{Quantum corrections to the linearized gravitational field of a point particle in de Sitter (dS) are known for the case of a large-$N$ conformal field theory (CFT)~\cite{froebverdaguer2016}. Here, we consider the dual setup, a point particle on a Randall--Sundrum dS brane-world of radius $H^{-1}$ in a five-dimensional anti-de Sitter bulk of radius $\ell$, and compute its linearized gravitational field to first order in $H^2 \ell^2$. Localized gravity on such a  brane is expected to be equivalent to 4D gravity, supplemented by terms quadratic in the curvature, and coupled to a CFT with a UV cut-off at $\ell^{-1}$. In this correspondence, the coefficient $c(\mu)$  of the Weyl-squared term runs with scale, while that in front of $R^2$ vanishes. On a flat background the former affects only contact terms, while on de Sitter it contributes to the long-range gravitational potentials. Matching to the flat-brane result fixes $c(\mu )$, which vanishes near the cut-off scale. With this determination, the Bardeen potentials in the linearized metric agree in the two descriptions to order $H^2 \ell^2$, with no adjustable parameters. Near the cosmological distance $H^{-1}$, logarithmic corrections to the potentials dominate over the known corrections on a flat brane-world.
}


\maketitle

\section{Introduction}

In a 5-dimensional ambient anti-de Sitter space (AdS) of radius $\ell$, Einstein gravity becomes effectively 4-dimensional in the vicinity of a domain wall (or 3-brane) of positive tension $\sigma$ \cite{RS,SMS,GT,GKR}. This is the so-called Randall-Sundrum II (RS) model, where an effective dimensional reduction occurs without the need of compactifying the fifth dimension. The reason is that light ``Kaluza-Klein'' (KK) excitations, whose momentum in the fifth direction is small compared with $\ell^{-1}$, are highly suppressed near the brane and almost decouple from matter on the brane. Then, at low energies, gravity is dominated by a normalizable zero mode, which is localized near the brane, and which reproduces the basic features of four-dimensional gravity.

Interestingly, the corrections to 4D Einstein gravity at distances larger than $\ell$ in this classical 5D setup take the same form as quantum corrections due to a large $N$ CFT coupled to gravity in 4D.  A first example was provided by the linearized metric of a point particle in a background Minkowski RS brane \cite{GT,GKR}, which was shown to coincide with the linearized metric of a point particle in 4D with quantum corrections due to a $\mathrm{U}(N)$, $\mathcal{N} = 4$ Super Yang--Mills (SYM) theory, in the large $N$ limit \cite{DL}. The classical 5D description corresponds to large $N$ and strong 't Hooft coupling $\lambda = g^2_\mathrm{YM} N \gg 1$, where $g_\mathrm{YM}$ is the Yang-Mills coupling. An explanation of this duality was given in \cite{Gubser,HHR}, based on the AdS/CFT correspondence \cite{Maldacena,GKP,Witten}. The 5D result of \cite{GT,GKR} is actually the same as that which is obtained with  a {\em weakly} coupled CFT in a perturbative calculation around flat space. This is not a coincidence: to linear order in the source, the response of a CFT in its vacuum is determined by conformal symmetry and the central charges \cite{froebverdaguer2016,Frob:2013ht}, which for $\mathcal{N} = 4$ SYM are determined by $N^2$ but do not depend on $g_\mathrm{YM}$.

Strong coupling makes a difference when the CFT is not in a conformal vacuum, either because it is excited, as in the case of finite temperature, or because the background is not conformally flat, as in the case of black holes. At finite temperature, the energy density and the entropy both scale as $N^2$, with an overall prefactor $f(\lambda)$ which at strong coupling is 3/4 of the weak-coupling value \cite{Gubser:1996de,Gubser:1998nz}. In the brane-world context, the dark radiation term of the Friedmann equation \cite{Gubser,GarrigaSasaki} can also be interpreted as thermal radiation of the strongly coupled CFT.\footnote{For two copies of SYM, in the conventions of \cite{HHR}, the energy and entropy densities at temperature $T$ are given by \cite{Gubser:1998nz} $\rho = f(\lambda) \pi^2 N^2 T^4$ and $s = f(\lambda) (4 \pi^2/3) N^2 T^3$, where the function of the 't Hooft coupling $\lambda$ has the limits $f \to 1$ at weak coupling and $f \to 3/4$ at strong coupling. As a simple example, a static Einstein universe solution can be found for the brane-world by placing a black hole at the center of the bulk \cite{GarrigaSasaki}. Substituting for $T$ the temperature on the brane, and using the identification \cite{HHR} $\ell^2/G_\mathrm{N} = 2 N^2/\pi$, the expressions for $\rho$ and $s$ reproduce, in the strong coupling limit, the dark-radiation density on the brane required by the 4D Friedmann equation, and the bulk black hole horizon entropy, as given in \cite{GarrigaSasaki} (at leading order in $\ell T$). Such an agreement was anticipated in \cite{HMS} (see footnote 10 in that reference).}
Another example where strong coupling matters is the Hawking evaporation of black holes on the brane. The weakly coupled picture suggests a radiated power of order $N^2$, in which case there would be no static black holes on the RS brane \cite{Tanaka:2002rb,Emparan:2002px}. At strong coupling, however, the effective number of radiated degrees of freedom has been argued to be of order one \cite{Fitzpatrick:2006cd,Figueras:2011va}, and indeed, static solutions have been constructed numerically \cite{Figueras:2011gd}, lending support to this picture (see \cite{Emparan:2020znc,Emparan22,Emparan23} for recent work).

In this paper we compute the linearized metric of a point particle on a de Sitter RS brane-world, generalizing the results of Ref. \cite{GT} to a cosmological setting. Even though de Sitter space has a temperature $H/2\pi$, it is still conformally flat, and the relevant dS invariant vacuum for a CFT is the conformal  vacuum. Therefore, the CFT calculation of \cite{froebverdaguer2016} holds for any coupling, weak or strong. The de Sitter background adds an infrared scale, which on the gravity side shows up as a mass gap of $3H/2$ between the zero mode and the KK continuum \cite{GarrigaSasaki}, and on the field theory side, the result is sensitive to the terms quadratic in the curvature in the 4D effective action. The comparison with \cite{froebverdaguer2016}, therefore, probes the correspondence in a more general setting.
As we shall see, matching to the flat-brane result fixes the coefficient of the Weyl-squared term, and with this determination the potentials agree in the two descriptions to order $H^2\ell^2$, with no adjustable parameters.
At distances approaching the cosmological scale $H^{-1}$, logarithmic corrections to the potentials become dominant relative to the known corrections on a flat brane.

The plan of the paper is the following. In Section \ref{genset} we introduce the setup and conventions. In Section \ref{perturbations} we describe our strategy and calculate the linearized gravitational field of a point particle on the brane. This is done in a perturbative expansion in $H \ell$. Our conclusions are summarized in Section \ref{conclusions}. The computational details are given in the Appendices.

\section{General setting}\label{genset}

We follow the conventions of Misner, Thorne and Wheeler~\cite{mtw}. Uppercase Latin indices are five-dimensional, Greek indices are four-dimensional (coordinates on the brane) and lowercase Latin indices are three-dimensional (spatial coordinates on the brane).

We consider a four-dimensional de~Sitter brane embedded in a five-dimensional ambient AdS spacetime, the bulk. We work in normal coordinates where the bulk metric reads
\begin{equation}
\label{eq:bulk_metric}
\total s^2 = {}^{(5)}g_{MN} \total x^M \total x^N = N^2(y) \total y^2 + g_{\mu\nu} \total x^\mu \total x^\nu
\end{equation}
and the brane is located at $y = 0$. In the bulk, the five-dimensional Einstein equations with negative cosmological constant $\Lambda = - 6 \ell^{-2}$ read
\begin{equation}
\label{eq:bulk_einstein}
{}^{(5)}R_{MN} - \frac{1}{2} {}^{(5)}R g_{MN} + \Lambda g_{MN} = 0 \eqend{,}
\end{equation}
and we require the solution to satisfy the appropriate junction conditions~\cite{israel1966} across the brane:
\begin{equation}
\label{eq:junction_k}
[ K_{\mu\nu} ] \equiv \lim_{\epsilon \to 0} \Big[ K_{\mu\nu}(y=\epsilon) - K_{\mu\nu}(y=-\epsilon) \Big] = 8 \pi G_{(5)} \left( T_{\mu\nu} - \frac{1}{3} g_{\mu\nu} g^{\alpha\beta} T_{\alpha\beta} \right) \eqend{.}
\end{equation}
Here, $G_{(5)}$ is the five-dimensional Newton constant, $T_{\mu\nu}$ is the stress tensor of the brane itself and any matter confined to it, and
\begin{equation}
\label{eq:extrinsic_k}
K_{\mu\nu} = - \frac{1}{2 N} \partial_y g_{\mu\nu},
\end{equation}
is the extrinsic curvature in these coordinates, with $K_{y\nu} = 0 = K_{yy}$. Performing a $4+1$-split, the five-dimensional Riemann tensor with indices tangential to the brane can be decomposed according to the Gau{\ss} equation
\begin{equation}
{}^{(5)}R_{\mu\nu\rho\sigma} = R_{\mu\nu\rho\sigma} + K_{\nu\rho} K_{\mu\sigma} - K_{\mu\rho} K_{\nu\sigma} \eqend{.}
\end{equation}
With one index normal to the brane, its decomposition is given by the Codazzi--Mainardi equation
\begin{equation}
{}^{(5)}R^y{}_{\nu\rho\sigma} = \frac{1}{N} \left( \nabla_\rho K_{\nu\sigma} - \nabla_\sigma K_{\nu\rho} \right) \eqend{,}
\end{equation}
and with two indices normal to the brane, we have
\begin{equation}
{}^{(5)}R^y{}_{\nu y\sigma} = \frac{1}{N} \partial_y K_{\nu\sigma} - \frac{1}{N} \nabla_\nu \nabla_\sigma N + K_{\nu\alpha} K^\alpha_\sigma \eqend{.}
\end{equation}
Using this decomposition, the bulk equations~\eqref{eq:bulk_einstein} reduce to
\begin{equations}[eq:bulk_decomposition]
&R + K^{\mu\nu} K_{\mu\nu} - K^2 + \frac{12}{\ell^2} = 0 \eqend{,} \\
&\nabla^\nu K_{\mu\nu} - \nabla_\mu K = 0 \eqend{,} \label{eq:bulk_decomposition_b} \\
&\partial_y K_{\mu\nu} - \nabla_\mu \nabla_\nu N + \left( R_{\mu\nu} + 2 K_{\mu\rho} K_\nu^\rho - K_{\mu\nu} K + \frac{4}{\ell^2} g_{\mu\nu} \right) N = 0 \eqend{.}
\end{equations}
We note that the second equation~\eqref{eq:bulk_decomposition_b} together with the junction condition~\eqref{eq:junction_k} implies that the brane stress tensor is conserved in four dimensions: $\nabla^\nu T_{\mu\nu} = 0$.

\subsection{Background brane}

The background solution consists of just the brane without additional matter, and consequently the brane stress tensor reads $T_{\mu\nu} = - \sigma g_{\mu\nu}$ with a constant tension $\sigma > 0$. In this case, we can take $N = 1$ and
\begin{equation}
\label{eq:background_metric}
g_{\mu\nu} = \Omega^2(y) \gamma_{\mu\nu}(x) \eqend{,}
\end{equation}
where $\gamma_{\mu\nu}$ is the four-dimensional de Sitter metric of the brane. This is an Einstein metric satisfying
\begin{equation}
\label{eq:background_ricci}
R_{\mu\nu}[\gamma] = 3 H^2 \gamma_{\mu\nu}
\end{equation}
with a constant $H > 0$, the Hubble rate. Since the conformal rescaling factor $\Omega$ of the metric~\eqref{eq:background_metric} does not depend on $x$, its Ricci tensor coincides with the one of $\gamma_{\mu\nu}$: $R_{\mu\nu}[g] = R_{\mu\nu}[\gamma]$~\eqref{eq:background_ricci}. For the extrinsic curvature~\eqref{eq:extrinsic_k}, we compute
\begin{equation}
\label{eq:background_extrinsic}
K_{\mu\nu} = - \gamma_{\mu\nu} \Omega \partial_y \Omega = \frac{1}{4} g_{\mu\nu} K \eqend{,} \qquad K = - 4 \Omega^{-1} \partial_y \Omega \eqend{.}
\end{equation}
Inserting these results into the bulk equations~\eqref{eq:bulk_decomposition}, the first one gives
\begin{equation}
\label{eq:background_omega_eq}
\left( \partial_y \Omega \right)^2 = H^2 + \frac{1}{\ell^2} \Omega^2 \eqend{,}
\end{equation}
and the remaining equations are automatically fulfilled.

Equation~\eqref{eq:background_omega_eq} has the solution~\cite{GarrigaSasaki}
\begin{equation}
\label{eq:background_omega}
\Omega = H \ell \sinh\left( \frac{y_0 - \abs{y}}{\ell} \right),
\end{equation}
with a constant $y_0 > 0$. Because the conformal factor $\Omega$ and thus the metric~\eqref{eq:background_metric} vanishes for $\abs{y} = y_0$, it follows that the coordinate $y$ only takes values in the finite interval $y \in [-y_0,y_0]$. Moreover, since $\gamma_{\mu\nu}$ should be the induced metric on the brane, we must have $\Omega(0) = 1$, which gives a relation between $y_0$ and the Hubble rate:
\begin{equation}
\frac{y_0}{\ell} = \operatorname{arcsinh}\left( \frac{1}{H \ell} \right) = \ln\left( \frac{2}{H \ell} \right) + \bigo{H^2\ell^2} \eqend{.}
\end{equation}
The extrinsic curvature~\eqref{eq:background_extrinsic} thus reads
\begin{equation}
K_{\mu\nu} = g_{\mu\nu} \coth\left( \frac{y_0 - \abs{y}}{\ell} \right) \frac{\sgn(y)}{\ell} \eqend{,}
\end{equation}
and finally the junction conditions~\eqref{eq:junction_k} determine $y_0$ in terms of the brane tension $\sigma$:
\begin{equation}
\label{eq:sigma_y0}
\coth\left( \frac{y_0}{\ell} \right) = \frac{4 \pi G_{(5)} \ell}{3} \sigma \eqend{.}
\end{equation}

Eliminating $y_0$ from the above formulas, we thus obtain the solution for the background brane metric, where the Hubble constant $H$ of the de Sitter brane is determined in terms of the brane tension $\sigma$ as
\begin{equation}
\label{eq:sigma_hubble}
\sqrt{1 + H^2 \ell^2} = \frac{4 \pi G_{(5)} \ell}{3} \sigma \eqend{.}
\end{equation}
For the following, it will be convenient to use the new coordinate
\begin{equation}
\zeta \equiv \exp\left( \frac{\abs{y}}{\ell} \right) \eqend{,} \quad \partial_y = \frac{\sgn{y}}{\ell} \zeta \partial_\zeta \eqend{,}
\end{equation}
in terms of which the conformal factor $\Omega$~\eqref{eq:background_omega} reads
\begin{equation}
\label{eq:background_omega_zeta}
\Omega(\zeta) = \frac{1 + \sqrt{1 + H^2 \ell^2}}{2 \zeta} + \frac{1 - \sqrt{1 + H^2 \ell^2}}{2} \zeta = \zeta^{-1}\left[ 1+ \frac{H^2\ell^2}{4} (1-\zeta^2)\right] + \bigo{H^4 \ell^4}
\end{equation}
[using the relations~\eqref{eq:sigma_y0} and~\eqref{eq:sigma_hubble}], and the total metric is given by
\begin{equation}
\total s^2 = \frac{\ell^2}{\zeta^2} \total \zeta^2 + \Omega(\zeta)^2 \gamma_{\mu\nu} \total x^\mu \total x^\nu \eqend{.}
\end{equation}
Also the coordinate $\zeta$ only takes values in a finite interval, which we can determine from the vanishing of the conformal factor~\eqref{eq:background_omega_zeta}: $\zeta \in [1,\zeta_0)$ with
\begin{equation}
\label{eq:zeta0}
\zeta_0 = \frac{1 + \sqrt{1 + H^2 \ell^2}}{H \ell} = \frac{2}{H \ell} \left( 1 + \frac{H^2 \ell^2}{4} \right) + \bigo{H^3\ell^3} \eqend{.}
\end{equation}
In these coordinates, the brane is located at $\zeta = 1$, and in the limit $H \to 0$ we recover the standard RS setup with a flat brane. In this limit also $\zeta_0 \to \infty$, and we see that a positively curved brane forces the transverse directions to have finite extent, while a flat brane imposes no such restriction. This flat-brane limit is attained for the critical value $\sigma = \sigma_\text{c} = 3/(4 \pi G_{(5)} \ell)$ of the brane tension. For $\sigma<\sigma_c$ the brane becomes negatively curved, i.e., an AdS brane. Our interest here is on the de Sitter brane, for which $\sigma> \sigma_c$.

\subsection{Perturbations}

We now add perturbations to the metric in the form
\begin{equation}
\label{eq:gmunu}
g_{\mu\nu} = \Omega^2 \left( \gamma_{\mu\nu} + h_{\mu\nu} \right) \eqend{,}
\end{equation}
as well as a stress tensor $T_{\mu\nu}^\text{M}$ for matter confined to the brane, such that the total brane stress tensor is $T_{\mu\nu} = - \sigma g_{\mu\nu} + T_{\mu\nu}^\text{M}$. Since the perturbation generically depends on $\zeta$, both the Ricci tensor and the extrinsic curvature obtain corrections. As before, since the conformal factor $\Omega$ only depends on $\zeta$, the Ricci tensors of $g_{\mu\nu}$ and $\gamma_{\mu\nu} + h_{\mu\nu}$ are the same. To first order in perturbations, we compute that
\begin{equation}
R_{\mu\nu}[g] = R_{\mu\nu}[\gamma+h] = 3 H^2 \gamma_{\mu\nu} + \nabla^\rho \nabla_{(\mu} h_{\nu)\rho} - \frac{1}{2} \nabla^2 h_{\mu\nu} - \frac{1}{2} \nabla_\mu \nabla_\nu h + \bigo{h^2} \eqend{,}
\end{equation}
where the covariant derivative $\nabla$ is the one obtained from the Levi-Civita connection of the metric $\gamma_{\mu\nu}$.\footnote{Since the conformal factor $\Omega$ only depends on $\zeta$, this is the same derivative as the one obtained from the Levi-Civita connection of $g_{\mu\nu}$.} For the extrinsic curvature, it follows that
\begin{equation}
K_{\mu\nu} = - \frac{\zeta}{2 \ell} \partial_\zeta g_{\mu\nu} = - \frac{\zeta}{\ell} \Omega^2 \left[ \left( \gamma_{\mu\nu} + h_{\mu\nu} \right) \partial_\zeta \ln \Omega + \frac{1}{2} \partial_\zeta h_{\mu\nu} \right] \eqend{.}
\end{equation}
We now insert these expansions into the bulk equations~\eqref{eq:bulk_decomposition} to obtain
\begin{equations}[eq:bulk_decomposition_pert]
\nabla^2 h_{\mu\nu} + \nabla_\mu \nabla_\nu h - 2 \nabla^\rho \nabla_{(\mu} h_{\nu)\rho} + 6 H^2 h_{\mu\nu} + \mathcal{D}_\zeta \left( h_{\mu\nu} + \frac{1}{2} \gamma_{\mu\nu} h \right) &= 0 \eqend{,} \\
\partial_\zeta \left( \nabla^\nu h_{\mu\nu} - \nabla_\mu h \right) &= 0 \eqend{,} \label{eq:mom_eq} \\
\left[ \zeta \partial_\zeta^2 + \left( 1 + 2 \zeta \partial_\zeta \ln \Omega \right) \partial_\zeta \right] h &= 0 \eqend{,} \label{eq:trace_eq}
\end{equations}
where $h \equiv \gamma^{\mu\nu} h_{\mu\nu}$ is the trace of the metric perturbation, and where we defined the differential operator
\begin{equation}
\label{eq:dzeta_def}
\mathcal{D}_\zeta \equiv \Omega^2 \ell^{-2} \left[ \zeta^2 \partial_\zeta^2 + \left( \zeta + 4 \zeta^2 \partial_\zeta \ln \Omega \right) \partial_\zeta \right] \eqend{.}
\end{equation}
The junction condition for the metric perturbation $h_{\mu\nu}$ can be derived from~\eqref{eq:junction_k}. Taking into consideration that $\zeta$ only depends on $\abs{y}$, we readily obtain the boundary condition
\begin{equation}
\label{eq:boundary_condition_pert}
\lim_{\zeta \to 1} \partial_\zeta h_{\mu\nu} = - 8 \pi G_{(5)} \ell \left( T_{\mu\nu}^\text{M} - \frac{1}{3} \gamma_{\mu\nu} \gamma^{\alpha\beta} T_{\alpha\beta}^\text{M} \right) \eqend{.}
\end{equation}
Here, we implicitly assume a $\mathrm{Z}_2$ symmetry of the bulk with respect to the brane, so that $h_{\mu\nu}$ may depend on $\abs{y}$, but not on the sign of $y$. Other than that, the equations are valid for any perturbation as long as it is small. In the next section, we solve these equations for a point particle confined to the brane.

\section{Point particle and scalar perturbations} \label{perturbations}

The stress tensor for a point particle on the brane has the form~\cite{Poisson:2011nh}
\begin{equation}
\label{eq:point_particle_stress}
T_{\mu\nu}^\text{PP} = \frac{m}{\sqrt{-g}} \int \frac{\total \xi_\mu}{\total \tau} \frac{\total \xi_\nu}{\total \tau} \delta^4(x-\xi(\tau)) \total \tau \eqend{,}
\end{equation}
where $\xi_\mu(\tau)$ gives the point particle's position depending on proper time $\tau$, and is normalized to
\begin{equation}
\label{eq:point_particle_norm}
g^{\mu\nu} \frac{\total \xi_\mu}{\total \tau} \frac{\total \xi_\nu}{\total \tau} = - 1 \eqend{.}
\end{equation}
For the explicit computation, we choose the conformally flat form of the de Sitter metric (the Poincar{\'e} patch) $\gamma_{\mu\nu} = a^2 \eta_{\mu\nu}$, where $a = - 1/(H \eta)$ is the scale factor depending on conformal time $\eta$, and $\eta_{\mu\nu}$ is the standard Minkowski metric. For a particle at rest at the origin of spatial Cartesian coordinates, we have $\total \xi_\mu / \total \tau = - a \delta^0_\mu$, where we have imposed the normalization~\eqref{eq:point_particle_norm}. Inserting this in the stress tensor~\eqref{eq:point_particle_stress}, we obtain
\begin{equation}
\label{eq:point_particle_rest}
T_{\mu\nu}^\text{PP} = m a^{-1} \delta_\mu^0 \delta_\nu^0 \delta^3(\vec{x}) \eqend{.}
\end{equation}

Since the background metric is invariant under spatial rotations and translations, the perturbations $h_{\mu\nu}$ can be classified according to their transformation behavior into scalar, vector and tensor modes. At linear order, they decouple, and for a point particle only the scalar modes are excited. There are four scalar modes, $\Sigma,\,\Delta,\, \Xi_0,$ and $\Xi$ in terms of which the metric perturbation reads
\begin{equation}
\label{eq:pert_in_scalar}
h_{\mu\nu} = 2 a^2 \left[ \delta^0_\mu \delta^0_\nu \Sigma + \frac{1}{3} \eta_{\mu\nu} \left( \Sigma - \Delta - 3 H^2 \Xi_0 \right) + \partial_{(\mu} \left[ \delta^0_{\nu)} H a^{-1} \Xi_0 + \delta_{\nu)}^i a^{-2} \partial_i \Xi \right] \right] \eqend{.}
\end{equation}
The Bardeen potentials~\cite{bardeen1980} can be obtained as the linear combinations\footnote{\label{bardeenpot} With these definitions, $\Phi_\text{A}$ and $\Phi_\text{H}$ coincide with Bardeen’s potentials \cite{bardeen1980}. In \cite{froebverdaguer2016}, $\Phi_\text{A}$ is defined with the opposite sign, $g_{00} = -a^2 (1-2\Phi_\text{A})$ in longitudinal gauge.}
\begin{equation}
\Phi_\text{A} = -\frac{1}{3} \left( 2 \Sigma + \Delta \right) \eqend{,} \quad \Phi_\text{H} = \frac{1}{3} \left( \Sigma - \Delta \right) \eqend{.} \label{BardeenAH}
\end{equation}
On the brane, $\Xi$ and $\Xi_0$ can be set to zero by a gauge transformation, but not in the bulk, since they have a non-trivial dependence on $\zeta$. Working in normal coordinates with the brane at $\zeta=1$\footnote{Later on we will consider more general gauges, involving a non-vanishing $\xi^\zeta\neq 0$, where the brane is bent in the new coordinate system (see Appendix \ref{branebending}).}, an infinitesimal change of coordinates $x^M \to x^M - \xi^M$  that does not introduce off-diagonal components $g_{\zeta\mu}$ in the bulk metric while keeping the brane at fixed $\zeta$ has $\xi^\zeta = 0$ and $\partial_\zeta \xi^\mu = 0$. That is, only the gauge transformations parallel to the brane remain, which read
\begin{equation}
h_{\mu\nu} \to h_{\mu\nu} + \left(\gamma_{\rho\nu} \partial_\mu \xi^\rho + \gamma_{\mu\rho}\partial_\nu \xi^\rho + 2 \gamma_{\mu\nu} H a \xi^0 \right),
\end{equation}
where the $\xi^\mu$ depends on the brane coordinates $x^\mu$ only. For the above scalar decomposition~\eqref{eq:pert_in_scalar}, for which we can take $\xi^\mu = \delta^\mu_0 \xi^0 + \delta_i^\mu \partial^i \xi$, this change entails
\begin{equation}
\label{eq:gauge}
\Sigma \to \Sigma \eqend{,} \quad \Delta \to \Delta \eqend{,} \quad \Xi \to \Xi + \xi \eqend{,} \quad \Xi_0 \to \Xi_0 - a H^{-1} \xi^0 \eqend{,}
\end{equation}
and we see that while we can set $\Xi$ and $\Xi_0$ to zero for any fixed value of $\zeta$ (for example, on the brane), we cannot do this in the whole bulk since $\xi_0$ and $\xi$ are independent of $\zeta$.

Inserting the metric perturbation~\eqref{eq:pert_in_scalar} into the equations of motion for the perturbation~\eqref{eq:bulk_decomposition_pert}, they result in
\begin{equations}[eq:scalar_pert_eom]
\mathcal{D}_\zeta \Sigma &= a^{-2} \Sigma'' - 2 H a^{-1} \Sigma' - a^{-2} \laplace \Sigma - 2 H^2 \Sigma \eqend{,} \\
\mathcal{D}_\zeta \Delta &= a^{-2} \Sigma'' + H a^{-1} \Sigma' - 2 H^2 \Delta \eqend{,} \\
\mathcal{D}_\zeta \Xi &= \frac{1}{3} \Sigma + \frac{2}{3} \Delta \eqend{,} \\
\mathcal{D}_\zeta \Xi_0 &= - \frac{5}{3} H^{-1} a^{-1} \Sigma' - 2 \Sigma + \frac{2}{3} H^{-1} a^{-1} \Delta' \eqend{,} \\
 0 & = \partial_\zeta \left[ 2 \left( \Delta' - \Sigma' \right) - 6 H a \Sigma + 6 H^3 a \Xi_0 + H a^{-1} \laplace \Xi_0 - a^{-2} \laplace \Xi' \right] \eqend{,} \label{eq:mom_time} \\
0 & = \partial_\zeta \partial_i \left[ 2 \Delta + 6 H^2 \Xi + H^2 \Xi_0 + H a^{-1} \Xi_0' - a^{-2} \Xi'' \right] \eqend{,} \label{eq:mom_space} \\
0 & = \left[ \zeta \partial_\zeta^2 + \left( 1 + 2 \zeta \partial_\zeta \ln \Omega \right) \partial_\zeta \right] \left[ \frac{1}{3} \left( \Sigma - 4 \Delta \right) + a^{-2} \laplace \Xi - 3 H^2 \Xi_0 - H a^{-1} \Xi_0' \right] \eqend{,} \label{eq:trace_scalar_eta}
\end{equations}
where a prime denotes a derivative with respect to conformal time $\eta$. The last three equations are the constraints~\eqref{eq:mom_eq} and~\eqref{eq:trace_eq}, written in terms of the scalar modes, which do not follow from the first four equations. The time and space components of the momentum constraint~\eqref{eq:mom_eq} give~\eqref{eq:mom_time} and~\eqref{eq:mom_space}, respectively, while~\eqref{eq:trace_scalar_eta} is the trace equation~\eqref{eq:trace_eq}. The trace of the metric perturbation~\eqref{eq:pert_in_scalar} is twice the expression in the second square bracket. In particular, as we shall see, the trace equation will be needed to determine the solution at order $H^2$. Finally, the boundary condition~\eqref{eq:boundary_condition_pert} results in
\begin{equations}[eq:scalar_pert_bdy]
\lim_{\zeta \to 1} \partial_\zeta \left( \Sigma + \frac{1}{2} \Delta \right) &= G_{(5)} \ell m a^{-3} \laplace \frac{1}{\abs{\vec{x}}} \eqend{,} \\
\lim_{\zeta \to 1} \partial_\zeta \left( 3 \Delta - 2 a^{-2} \laplace \Xi \right) &= \lim_{\zeta \to 1} \partial_\zeta \Xi_0 = \lim_{\zeta \to 1} \partial_\zeta \partial_i \partial_0 \left( a^{-2} \Xi \right) = \lim_{\zeta \to 1} \partial_\zeta \left( 3 \partial_i \partial_j - \delta_{ij} \laplace \right) \Xi = 0 \eqend{,}
\end{equations}
where we used that $\laplace \abs{\vec{x}}^{-1} = - 4 \pi \delta^3(\vec{x})$.

\subsection{Solutions}

We note that both the equations of motion~\eqref{eq:scalar_pert_eom} and the boundary condition~\eqref{eq:scalar_pert_bdy} are invariant under the rescaling
\begin{equation}
\vec{x} \to \lambda \vec{x} \eqend{,} \qquad \eta \to \lambda \eta \eqend{.}
\end{equation}
We can thus look for solutions which are also invariant under this rescaling, i.e., only depend on the physical distance on the spatial hypersurfaces $\hat{x}^i \equiv a x^i$, and more specifically only on $\hat{r}$. A short computation shows that the derivatives transform according to
\begin{equation}
\laplace = a^2 \hat{\laplace} \eqend{,} \quad \partial_\eta = H a \hat{r} \partial_{\hat{r}} \eqend{,} \quad \partial_\eta^2 = H^2 a^2 \hat{r}^2 \hat{\laplace} \eqend{,} \quad \laplace \partial_\eta = H a^3 \left( \hat{r} \partial_{\hat{r}} + 2 \right) \hat{\laplace} \eqend{,}
\end{equation}
and the equations of motion~\eqref{eq:scalar_pert_eom} reduce to
\begin{equations}[eq:scalar_pert_eom_hat]
\mathcal{D}_\zeta \Sigma &= - \hat{\laplace} \Sigma + H^2 \left( \hat{r}^2 \hat{\laplace} - 2 \hat{r} \partial_{\hat{r}} - 2 \right) \Sigma \eqend{,} \\
\mathcal{D}_\zeta \Delta &= H^2 \hat{r}^2 \hat{\laplace} \Sigma + H^2 \hat{r} \partial_{\hat{r}} \Sigma - 2 H^2 \Delta \eqend{,} \\
\mathcal{D}_\zeta \Xi &= \frac{1}{3} \Sigma + \frac{2}{3} \Delta \eqend{,} \\
\mathcal{D}_\zeta \Xi_0 &= \frac{2}{3} \hat{r} \partial_{\hat{r}} \Delta - \frac{5}{3} \hat{r} \partial_{\hat{r}} \Sigma - 2 \Sigma \eqend{,} \label{eq:scalar_pert_eom_hat_xi0} \\
 0 & = \partial_\zeta \left[ 2 \hat{r} \partial_{\hat{r}} \left( \Delta - \Sigma \right) - 6 \Sigma + \hat{\laplace} \Xi_0 - \left( \hat{r} \partial_{\hat{r}} + 2 \right) \hat{\laplace} \Xi + 6 H^2 \Xi_0 \right] \eqend{,} \label{eq:mom_time_hat} \\
 0 & = \partial_\zeta \partial_{\hat{r}} \left[ 2 \Delta + H^2 \left( 6 \Xi + \Xi_0 + \hat{r} \partial_{\hat{r}} \Xi_0 - \hat{r}^2 \hat{\laplace} \Xi \right) \right] \eqend{,} \label{eq:mom_space_hat} \\
 0 & = \left[ \zeta \partial_\zeta^2 + \left( 1 + 2 \zeta \partial_\zeta \ln \Omega \right) \partial_\zeta \right] \left[ \frac{1}{3} \left( \Sigma - 4 \Delta \right) + \hat{\laplace} \Xi - H^2 \left( 3 + \hat{r} \partial_{\hat{r}} \right) \Xi_0 \right] \eqend{,} \label{eq:trace_scalar}
\end{equations}
while the boundary conditions~\eqref{eq:scalar_pert_bdy} give
\begin{equations}[eq:scalar_pert_bdy_hat]
\lim_{\zeta \to 1} \partial_\zeta \Sigma &= G_{(5)} \ell m \hat{\laplace} \frac{1}{\hat{r}} \eqend{,} \\
\lim_{\zeta \to 1} \partial_\zeta \Delta &= \lim_{\zeta \to 1} \partial_\zeta \Xi_0 = \lim_{\zeta \to 1} \partial_\zeta \partial_{\hat{r}} \Xi = 0 \eqend{.}
\end{equations}

A full solution of these equations is difficult to obtain, but we can solve them in an expansion in $H^2$. For this, we write
\begin{equation}
\Sigma = \Sigma^{(0)} + H^2 \Sigma^{(1)} + \bigo{H^4 \ell^2}
\end{equation}
and similarly for $\Delta$, $\Xi$ and $\Xi_0$. From its definition~\eqref{eq:dzeta_def}, we compute the expansion of the differential operator $\mathcal{D}_\zeta$:
\begin{splitequation}
\label{eq:dzeta_expansion}
\mathcal{D}_\zeta &= \mathcal{D}^{(0)}_\zeta + H^2 \mathcal{D}^{(1)}_\zeta + \bigo{H^4 \ell^2} \\
&= \frac{1}{\ell^2 \zeta^2} \left( \zeta^2 \partial_\zeta^2 - 3 \zeta \partial_\zeta \right) + H^2 \left( \frac{1-\zeta^2}{2} \partial_\zeta^2 - \frac{3+\zeta^2}{2 \zeta} \partial_\zeta \right) + \bigo{H^4 \ell^2} \eqend{.}
\end{splitequation}
We now have all the ingredients to solve~\eqref{eq:scalar_pert_eom_hat}, which we do in the subsequent subsections.

We also need to impose regularity of the solution in the bulk. At the lowest order in an expansion in $H \ell$, the brane is flat, and the range of the holographic coordinate $\zeta$ is infinite. In this case, we will require that the perturbed metric $g_{\mu\nu}$~\eqref{eq:gmunu} stays finite in the infrared, at large 
$\zeta$. As we shall see, the perturbations in Gaussian normal coordinates contain terms which grow as quartic polynomials
in $\zeta$. This is due to the fact that the normals to a de Sitter brane all meet at the bulk horizon, so that Gaussian normal coordinates become singular there. As we shall see in Appendix \ref{branebending}, such polynomial terms can be eliminated by a ``brane-bending'' gauge transformation with $\xi^\zeta\neq 0$.

\subsection{Order \texorpdfstring{$H^0$}{H0}}

At lowest order in $H^2$, we have to solve
\begin{equation}
\label{eq:h0_eom}
\mathcal{D}^{(0)}_\zeta \Sigma^{(0)} = - \hat{\laplace} \Sigma^{(0)} \eqend{,} \quad \mathcal{D}^{(0)}_\zeta \Delta^{(0)} = 0 \eqend{,} \quad \mathcal{D}^{(0)}_\zeta \Xi^{(0)} = \frac{1}{3} \Sigma^{(0)} + \frac{2}{3} \Delta^{(0)}
\end{equation}
with the boundary conditions on the brane
\begin{equation}
\label{eq:h0_bdy}
\lim_{\zeta \to 1} \partial_\zeta \Sigma^{(0)} = G_{(5)} \ell m \hat{\laplace} \frac{1}{\hat{r}} \eqend{,} \quad \lim_{\zeta \to 1} \partial_\zeta \Delta^{(0)} = \lim_{\zeta \to 1} \partial_\zeta \partial_{\hat{r}} \Xi^{(0)} = 0 \eqend{.}
\end{equation}
To solve these equations, we go to spatial Fourier space, writing
\begin{equation}
\label{eq:fourier_convention}
\Sigma^{(0)}(\hat{\vec{x}},\zeta) = \int \tilde{\Sigma}^{(0)}(\vec{p},\zeta) \mathe^{\mathi \vec{p} \hat{\vec{x}}} \frac{\total^3 p}{(2\pi)^3}
\end{equation}
and similarly for the other fields. For the Fourier transform of the source, we obtain
\begin{equation}
\hat{\laplace} \frac{1}{\hat{r}} = - 4 \pi \delta^3(\hat{\vec{x}}) = - 4 \pi \int \mathe^{\mathi \vec{p} \hat{\vec{x}}} \frac{\total^3 p}{(2\pi)^3} \eqend{.}
\end{equation}

We start with the equation for $\Sigma^{(0)}$. For $\zeta \neq 1$, the general solution is given by~\eqref{eq:app_bessel_zetaknu_e}
\begin{equation}
\label{eq:tildesigma0_sol}
\tilde{\Sigma}^{(0)}(\vec{p},\zeta) = \zeta^2 \operatorname{K}_2\left( \ell \abs{\vec{p}} \zeta \right) f_1(\vec{p}) + \zeta^2 \operatorname{I}_2\left( \ell \abs{\vec{p}} \zeta \right) f_2(\vec{p}) \eqend{,}
\end{equation}
where $\operatorname{K}_2$ and $\operatorname{I}_2$ are modified Bessel functions, and $f_1$ and $f_2$ are so far arbitrary functions. To determine them, we employ the boundary conditions, one of which is the regularity condition in the bulk, which implies that the leading term as $\zeta \to \infty$ must vanish. Since $\operatorname{K}_2$ is exponentially decaying and $\operatorname{I}_2$ is exponentially growing as $\zeta \to \infty$, we have to choose $f_2 = 0$. The other boundary condition is given by the junction condition on the brane~\eqref{eq:h0_bdy}, which determines
\begin{equation}
\label{eq:tildesigma0_f1}
f_1(\vec{p}) = - \frac{4 \pi G_{(5)} \ell m}{\lim_{\zeta \to 1} \partial_\zeta \left[ \zeta^2 \operatorname{K}_2\left( \ell \abs{\vec{p}} \zeta \right) \right]} = \frac{4 \pi G_{(5)} \ell m}{\ell \abs{\vec{p}} \operatorname{K}_1\left( \ell \abs{\vec{p}} \right)} \eqend{.}
\end{equation}

For $\Delta^{(0)}$, we obtain the solution~\eqref{eq:app_bessel_d0poly}
\begin{equation}
\label{eq:tildedelta0_sol}
\tilde{\Delta}^{(0)} = f_3(\vec{p}) + \zeta^4 f_4(\vec{p}) \eqend{,}
\end{equation}
and in this case the boundary condition of Eq.\eqref{eq:scalar_pert_bdy_hat} on the brane fixes $f_4 = 0$, while $f_3$ is so far unconstrained. To determine $f_3$, we instead need to solve the equation for $\tilde{\Xi}^{(0)}$, which depends on $\tilde{\Sigma}^{(0)}$ and $\tilde{\Delta}^{(0)}$ as sources. Using the identities in appendix~\ref{app:bessel}, it is easy to verify that the most general solution for $\tilde{\Xi}^{(0)}$ reads
\begin{equation}
\label{eq:tildexi0_sol}
\tilde{\Xi}^{(0)} = \frac{4 \pi G_{(5)} \ell m}{3 \ell \abs{\vec{p}}^3 \operatorname{K}_1\left( \ell \abs{\vec{p}} \right)} \zeta^2 \operatorname{K}_2\left( \ell \abs{\vec{p}} \zeta \right) - \frac{\ell^2}{6} f_3(\vec{p}) \zeta^2 + f_5(\vec{p}) \zeta^4 + f_6(\vec{p}) \eqend{.}
\end{equation}
We can set $f_6 = 0$ by a gauge transformation of the form \eqref{eq:gauge}, since it doesn't depend on $\zeta$. 
We show in Appendix \ref{appendixf7} that from the trace equation~\eqref{eq:trace_eq} it follows that $f_5 = 0$ and
\begin{equation}
\label{eq:tildedelta0_f3}
f_3(\vec{p}) = - \frac{4 \pi G_{(5)} m}{\ell \vec{p}^2} \eqend{.}
\end{equation}
The latter equation can also be found from the junction condition~\eqref{eq:h0_bdy}.

Since on the brane for $\zeta = 1$ we can set $\Xi$ and $\Xi_0$ to zero by a gauge transformation~\eqref{eq:gauge}, we have thus solved the problem at order $H^0$ for the physical scalar modes $\Sigma$ and $\Delta$ there. Expanding for small $\ell$, on the brane we obtain
\begin{equations}[eq:result_sigma0delta0]
\begin{split}
\tilde{\Sigma}^{(0)} \Big\rvert_\text{brane} &= \frac{4 \pi G_{(5)} m}{\ell} \frac{\ell \operatorname{K}_2\left( \ell \abs{\vec{p}} \right)}{\abs{\vec{p}} \operatorname{K}_1\left( \ell \abs{\vec{p}} \right)} \\
&= \frac{4 \pi G_{(5)} m}{\ell} \left[ \frac{2}{\vec{p}^2} - \ell^2 \left[ \gamma + \ln\left( \frac{\abs{\vec{p}} \ell}{2} \right) \right] + \bigo{\ell^4 \vec{p}^2 \ln^2( \abs{\vec{p}} \ell) } \right] \eqend{,}
\end{split} \\
\tilde{\Delta}^{(0)} \Big\rvert_\text{brane} &= - \frac{4 \pi G_{(5)} m}{\ell} \frac{1}{\vec{p}^2} \eqend{,}
\end{equations}
where $\gamma$ is the Euler-Mascheroni constant. It only remains to Fourier transform back to real space, which we will do at the end. For $\hat{r} > 0$, the logarithm in $\tilde{\Sigma}^{(0)}$ gives the correction of order $\ell^2/\hat{r}^2$, while the constant which accompanies it gives a contact term proportional to $\delta^3(\hat{\vec{x}})$. The latter will be used in Sec.~\ref{sec:final} to fix the Wilson coefficients of the 4D description.

\subsection{Order \texorpdfstring{$H^2$}{H2}}

At next order, we have to solve
\begin{equations}[eq:h2_eom]
\mathcal{D}^{(0)}_\zeta \Sigma^{(1)} &= - \hat{\laplace} \Sigma^{(1)} - \left( \mathcal{D}_\zeta^{(1)} - \hat{r}^2 \hat{\laplace} + 2 \hat{r} \partial_{\hat{r}} + 2 \right) \Sigma^{(0)} \eqend{,} \\
\mathcal{D}^{(0)}_\zeta \Delta^{(1)} &= \left( \hat{r}^2 \hat{\laplace} + \hat{r} \partial_{\hat{r}} \right) \Sigma^{(0)} - \left( \mathcal{D}_\zeta^{(1)} + 2 \right) \Delta^{(0)} \eqend{,} \\
\mathcal{D}^{(0)}_\zeta \Xi^{(1)} &= \frac{1}{3} \Sigma^{(1)} + \frac{2}{3} \Delta^{(1)} - \mathcal{D}^{(1)}_\zeta \Xi^{(0)} \eqend{,}
\end{equations}
and since the source on the brane has already been fully incorporated at order $H^0$~\eqref{eq:h0_bdy}, all boundary conditions are now:
\begin{equation}
\label{eq:h2_bdy}
\lim_{\zeta \to 1} \partial_\zeta \Sigma^{(1)} = \lim_{\zeta \to 1} \partial_\zeta \Delta^{(1)} = \lim_{\zeta \to 1} \partial_\zeta \partial_{\hat{r}} \Xi^{(1)} = 0 \eqend{.}
\end{equation}
In addition, the solution must satisfy the constraints~\eqref{eq:mom_time_hat}, \eqref{eq:mom_space_hat} and~\eqref{eq:trace_scalar}, which are not contained in~\eqref{eq:h2_eom}. The momentum constraints~\eqref{eq:mom_time_hat} and~\eqref{eq:mom_space_hat} are satisfied, at orders $H^0$ and $H^2$, by the solution given below and in appendices~\ref{app:solh2} and~\ref{app:xi0}. 
The trace equation~\eqref{eq:trace_scalar} is more restrictive and has been used to determine the functions $f_i$.

The solution of these equations proceeds along the same lines as for the order $H^0$ terms, but is somewhat lengthy since we now have to consider source terms on the right-hand side of the equations of motion~\eqref{eq:h2_eom}. We give the complete derivation in Appendices \ref{app:solh2},\ \ref{appendixf7} and \ref{app:xi0} (see Eqs. \refeq{eq:tildesigma1_sol}, \refeq{eq:tildedelta1_sol}, \refeq{eq:tildedelta1_f7}) and only state the results here. Moreover, we are only interested in the solution for $\Sigma$ and $\Delta$ on the brane at $\zeta = 1$, which reads
\begin{splitequation}
\label{eq:result_sigma1}
\tilde{\Sigma}^{(1)} \Big\rvert_\text{brane} &= \frac{2 \pi G_{(5)} \ell m}{\vec{p}^2 \operatorname{K}_1\left( \ell \abs{\vec{p}} \right)^3} \bigg[ \ell^2 \vec{p}^2 \operatorname{K}_1\left( \ell \abs{\vec{p}} \right)^3 + 4 \ell \abs{\vec{p}} \operatorname{K}_1\left( \ell \abs{\vec{p}} \right)^2 \operatorname{K}_2\left( \ell \abs{\vec{p}} \right) \\
&\qquad+ 3 \left( 2 - \ell^2 \vec{p}^2 \right) \operatorname{K}_1\left( \ell \abs{\vec{p}} \right) \operatorname{K}_2\left( \ell \abs{\vec{p}} \right)^2 - 7 \ell \abs{\vec{p}} \operatorname{K}_2\left( \ell \abs{\vec{p}} \right)^3 + 2 \ell^2 \abs{\vec{p}}^2 \frac{\operatorname{K}_2\left( \ell \abs{\vec{p}} \right)^4}{\operatorname{K}_1\left( \ell \abs{\vec{p}} \right)} \bigg] \\
&= - \frac{4 \pi G_{(5)} m}{\ell} \frac{2 \ell^2}{\vec{p}^2} \left[ 1 + \gamma + \ln\left( \frac{\abs{\vec{p}} \ell}{2} \right) + \bigo{ \ell^2 \vec{p}^2 \ln^2(\abs{\vec{p}} \ell) } \right] \raisetag{2em}
\end{splitequation}
and
\begin{splitequation}
\label{eq:result_delta1}
\tilde{\Delta}^{(1)} \Big\rvert_\text{brane} &= \frac{4 \pi G_{(5)} m}{\abs{\vec{p}}^3 \operatorname{K}_1\left( \ell \abs{\vec{p}} \right)^3} \Big[ 4 \ell \abs{\vec{p}} \operatorname{K}_1\left( \ell \abs{\vec{p}} \right)^3 + \left( 15 - 2 \ell^2 \vec{p}^2 \right) \operatorname{K}_1\left( \ell \abs{\vec{p}} \right)^2 \operatorname{K}_2\left( \ell \abs{\vec{p}} \right) \\
&\qquad- 10 \ell \abs{\vec{p}} \operatorname{K}_1\left( \ell \abs{\vec{p}} \right) \operatorname{K}_2\left( \ell \abs{\vec{p}} \right)^2 + 2 \ell^2 \vec{p}^2 \operatorname{K}_2\left( \ell \abs{\vec{p}} \right)^3 \Big] { - \frac{2 \pi G_{(5)} m}{\ell (\vec{p}^2)^2} \left( 12 + \ell^2 \vec{p}^2 \right)} \\
&= \frac{4 \pi G_{(5)} m}{\ell} \frac{\ell^2}{\vec{p}^2} \left[ { - \frac{1}{2}} + \gamma + \ln\left( \frac{\abs{\vec{p}} \ell}{2} \right) + \bigo{ \ell^2 \vec{p}^2 \ln^2(\abs{\vec{p}} \ell) } \right] \eqend{.} \raisetag{2em}
\end{splitequation}
Again the Fourier transform back to real space remains, which we will do in the next subsection.

\subsection{Final result}
\label{sec:final}

We first express the results~\eqref{eq:result_sigma0delta0}, \eqref{eq:result_sigma1} and~\eqref{eq:result_delta1} using the four-dimensional Newton constant $G_\text{N}$, which is related to the five-dimensional one $G_{(5)}$ by $G_{(5)} = G_\text{N} \ell$~\cite{SMS,GKR,Gubser}. To obtain the results for the scalar modes in position space, we then perform the inverse Fourier transform. The required transforms for $\abs{\vec{p}}^{-2}$ and $\abs{\vec{p}}^{-2} \ln \abs{\vec{p}}$ are determined in appendix~\ref{app:fourier}, and we obtain
\begin{equations}[eq:result_sigmadelta_final]
\Sigma \big\rvert_\text{brane}(\hat{r}) &= \frac{2 G_\text{N} m}{\hat{r}} \left[ 1 + \frac{\ell^2}{2 \hat{r}^2} - H^2 \ell^2 + H^2 \ell^2 \ln\left( \frac{2 \hat{r}}{\ell} \right) + \bigo{ \frac{\ell^4}{\hat{r}^4} \ln^2\left( \frac{\ell}{\hat{r}} \right) } + \bigo{H^4 \ell^4} \right] \eqend{,} 
\\
\Delta \big\rvert_\text{brane}(\hat{r}) &= - \frac{G_\text{N} m}{\hat{r}} \left[ 1 + {\frac{1}{2}} H^2 \ell^2 + H^2 \ell^2 \ln\left( \frac{2 \hat{r}}{\ell} \right) + \bigo{ \frac{H^2\ell^6  }{\hat{r}^4} \ln^2\left( \frac{\ell}{\hat{r}} \right) } + \bigo{H^4 \ell^4} \right]
\end{equations}
for $\hat{r} > 0$. 
In terms of the Bardeen potentials \cite{bardeen1980}, given in Eq. (\ref{BardeenAH}), we have 
\begin{equations}
[eq:resultBardeen]
\Phi_\text{A} &= -\frac{ G_\text{N} m}{\hat{r}} \left[ 1 + {2\over 3} \frac{\ell^2}{\hat{r}^2}+ H^2\ell^2\left[\ln\left( \frac{2 \hat{r}}{\ell} \right){-{3\over 2}}\right] + ... \right] \eqend{,} \\
\Phi_\text{H} &=  \frac{G_\text{N} m}{\hat{r}} \left[ 1 + {1\over 3} \frac{\ell^2}{\hat{r}^2}+  H^2 \ell^2\left[ \ln\left( \frac{2 \hat{r}}{\ell} \right){-{1\over 2}}\right] + ...\right] \eqend{.}
\end{equations}
{Note that the $H^2\ell^2$ correction dominates over the flat space correction $\ell^2/\hat r^2$ as we approach cosmological distances $\hat r \sqrt{\ln(\hat{r}/\ell)} \gtrsim H^{-1}$.

We now expect that this result for localized gravity on the dS brane is equivalent to the one obtained in four-dimensional gravity coupled to a CFT, analogous to what happens for a flat brane~\cite{DL}. In that case, the equivalence is obtained via the identification
\begin{equation}
\label{eq:identification}
\ell^2 = 64 \pi b \ell_\text{Pl}^2
\end{equation}
between the bulk AdS radius $\ell$, the CFT central charge $b$ and the Planck length $\ell_\text{Pl} = \sqrt{G_\text{N}}$ of four-dimensional gravity.
Here $b = N^2/(32\pi^2)$, with $\ell^3/G_{(5)} = 2 N^2/\pi$, is twice the value for a single $\mathcal{N} = 4$ U($N$) theory, because each side of the brane supports a CFT \cite{HHR}.

The scalar potentials $\Sigma$ and $\Delta$ sourced by a point particle in dS interacting with a CFT have been computed in~\cite{froebverdaguer2016}. In our conventions (see footnote \ref{bardeenpot}) the result reads\footnote{We detected a typo in Eq. (2.53) of~\cite{froebverdaguer2016}, where we should replace $10 b'\to 6b'$ and $6b' \to 2b'$. In their final Eqs. (5.1) and (5.2), this results in the replacement $3b'\to b'$.}
\begin{equations}[eq:result_sigmadelta_qft]
\Phi_\text{A}^\text{QFT} &= -\frac{G_\text{N} m}{\hat{r}} \left[ 1 + \frac{128}{3} \pi b \frac{\ell_\text{Pl}^2}{\hat{r}^2} + 32 \pi \ell_\text{Pl}^2 H^2 \left( \beta - 4 b - b' + 2 c(\mu) + 2 b \ln \left( \mathe^\gamma \mu \hat{r} \right) \right) \right] \eqend{,} \\
\Phi_\text{H}^\text{QFT} &=  \frac{G_\text{N} m}{\hat{r}} \left[ 1 + \frac{64}{3} \pi b \frac{\ell_\text{Pl}^2}{\hat{r}^2} + 32 \pi \ell_\text{Pl}^2 H^2 \left( \beta -2b- b' + 2 c(\mu) + 2 b \ln \left( \mathe^\gamma \mu \hat{r} \right) \right) \right] \eqend{,}
\end{equations}
where $b$ and $b'$ are the coefficients that multiply the square of the Weyl tensor and the Euler density in the trace (conformal) anomaly of the stress tensor (the central charges of the CFT), 
\begin{equation}
\label{anomaly}
\langle T^\mu{}_\mu \rangle = b \, C_{\mu\nu\rho\sigma} C^{\mu\nu\rho\sigma} + b' \, \left( R_{\mu\nu\rho\sigma} R^{\mu\nu\rho\sigma} - 4 R_{\mu\nu} R^{\mu\nu} + R^2 \right) \eqend{.}
\end{equation}
Moreover, $\beta$ is the coefficient of the square of the Ricci scalar in the gravitational part of the effective action (this coupling does not run at one loop for corrections due to a CFT), $\mu$ is the renormalization scale, and $c(\mu)$ is the running coupling accompanying the square of the Weyl tensor,
\begin{equation}
\label{betagrav}
S_\mathrm{4D}^\mathrm{grav} = \int \left[ \frac{R}{16 \pi G_\mathrm{N}} + c(\mu) C_{\mu\nu\rho\sigma} C^{\mu\nu\rho\sigma} + \frac{\beta}{12} R^2 \right] \sqrt{-g} \total^4 x \eqend{.}
\end{equation}

That the $R^2$ term is absent in this correspondence is well known~\cite{HHR,Shiromizu:2001jm,KS02}, and can be seen directly from the effective Einstein equations on the brane~\cite{SMS},
\begin{equation}
G_{\mu\nu} = 8 \pi G_\text{N} T_{\mu\nu} + \kappa_5^4 \pi_{\mu\nu} - E_{\mu\nu} \eqend{,}
\label{eq:sms}
\end{equation}
where $\kappa_5^2 = 8 \pi G_{(5)}$, $\pi_{\mu\nu}$ is quadratic in the stress tensor of matter on the brane,\footnote{Here, the brane tension $\sigma$ has been split into the critical tension $\sigma_\text{c}$, for which the four-dimensional cosmological constant vanishes, and the vacuum energy density $\sigma - \sigma_\text{c}$, which is included in $T_{\mu\nu}$. With this split, $G_\text{N} = G_{(5)}/\ell$. Defining Newton's constant with the full tension, as in~\cite{SMS}, gives instead $G_\text{N} \sqrt{1 + H^2 \ell^2}$. The difference is accounted for by the cross term between the vacuum energy and the stress tensor of the source in $\pi_{\mu\nu}$.} and $E_{\mu\nu}$ is the projection of the bulk Weyl tensor onto the brane. Since $E_{\mu\nu}$ is traceless, the trace of~\eqref{eq:sms} only involves $T$ and $\pi^\mu{}_\mu = \frac{1}{4} \left( T_{\mu\nu} T^{\mu\nu} - \frac{1}{3} T^2 \right)$. To leading order in $\ell$, we can use the four-dimensional Einstein equations to express $T_{\mu\nu}$ in terms of the curvature in this quadratic term, which then becomes
\begin{equation}
\frac{\ell^2}{4} \left( R_{\mu\nu} R^{\mu\nu} - \frac{1}{3} R^2 \right) = \frac{\ell^2}{8} \left( C_{\mu\nu\rho\sigma} C^{\mu\nu\rho\sigma} - \mathcal{E} \right) \eqend{,}
\end{equation}
where $\mathcal{E} = R_{\mu\nu\rho\sigma} R^{\mu\nu\rho\sigma} - 4 R_{\mu\nu} R^{\mu\nu} + R^2$ is the Euler density. As noted in~\cite{Shiromizu:2001jm}, this term plays the role of $8 \pi G_\text{N} \langle T^\mu{}_\mu \rangle$ in the dual picture. Comparing with~\eqref{anomaly}, we have $b = \ell^2/(64 \pi G_\text{N})$, in agreement with~\eqref{eq:identification}, and $b' = - b$. Also, it does not contain a $\Box R$ term, in agreement with the holographic Weyl anomaly~\cite{Henningson:1998gx}. On the other hand, the term $R^2$ in the action~\eqref{betagrav} contributes a term $(\beta/2) \Box R$ to the trace of the gravitational field equations. Hence, $\beta = 0$.

The coefficient $c(\mu)$ can be fixed by comparing the results at order $H^0$. In momentum space, the flat-space limit of the results of~\cite{froebverdaguer2016} reads (see Appendix~\ref{app:flatcft})
\begin{equations}[eq:flat_qft]
\tilde{\Sigma}^\text{QFT} &= 4 \pi G_\text{N} m \left[ \frac{2}{\vec{p}^2} + 64 \pi \ell_\text{Pl}^2 \left( c(\mu) - b \ln \frac{\abs{\vec{p}}}{\mu} \right) \right] \eqend{,} \\
\tilde{\Delta}^\text{QFT} &= - 4 \pi G_\text{N} m \left[ \frac{1}{\vec{p}^2} + 8 \pi \ell_\text{Pl}^2 \beta \right] \eqend{.}
\end{equations}
The combination $c(\mu) - b \ln(\abs{\vec{p}}/\mu)$, which does not depend on $\mu$, is the coefficient of the Weyl-squared term in momentum space. In position space, its logarithm gives the corrections of order $\ell_\text{Pl}^2/\hat{r}^2$, which were matched in~\cite{DL}, while $c(\mu)$ and $\beta$ only give contact terms. Comparing with~\eqref{eq:result_sigma0delta0}, with $G_{(5)} = G_\text{N} \ell$ and~\eqref{eq:identification}, the contact term in $\tilde{\Delta}$ requires $\beta = 0$, in agreement with the argument above, while that in $\tilde{\Sigma}$ requires
\begin{equation}
c(\mu) = -b \ln(\mu/\mu_\ell) \eqend{,} \qquad \mu_\ell \equiv 2 \mathe^{-\gamma} \ell^{-1} \approx 1.12 \, \ell^{-1} \eqend{.}
\label{wilsonc}
\end{equation}
Thus, $\mu_\ell$ is the momentum at which the coefficient of the Weyl-squared term vanishes. In the regime where the four-dimensional description is valid, $\mu \ll \ell^{-1}$, the coefficient $c(\mu)$ is positive and grows logarithmically as the scale is decreased below the cut-off.

At order $H^2$, comparing Eq. \eqref{eq:result_sigmadelta_qft} with the 5D gravity
result~\eqref{eq:result_sigmadelta_final}, we find agreement in all the terms in the square brackets, with the same identification~\eqref{eq:identification} as in the case of a flat brane, provided that
\begin{equation}
\beta = b +  b' - 2 c(\mu) - 2 b \ln \left( \mathe^\gamma \frac{\mu \ell}{2} \right) \eqend{.}\label{betarel}
\end{equation}
With $b' = - b$, $\beta = 0$ and $c(\mu)$ given by~\eqref{wilsonc}, this relation is satisfied identically. Therefore, once the Wilson coefficients have been fixed in flat space, the corrections of order $H^2 \ell^2$ to both potentials agree in the two descriptions, with no adjustable parameters.
Note that $\beta$, $c(\mu)$ and $G_\text{N}$ enter the two potentials in the same way. Hence, the difference between the constant terms in the two square brackets (a ``gravitational slip'' at order $H^2 \ell^2$) does not depend on them, and it provides a test of the correspondence which is independent of the choice~\eqref{betarel}. This difference is $- H^2 \ell^2$ in both pictures.\footnote{Outside the source, the trace of~\eqref{eq:sms} implies that the Ricci scalar is unperturbed. The potentials~\eqref{eq:result_sigmadelta_final} satisfy this condition through a cancellation between the logarithmic terms and the flat-brane corrections evaluated on the de Sitter background. Given the flat-brane corrections, this condition fixes the coefficients of the logarithms and the slip, but not the common constant term, which is where $c(\mu)$ enters. We thank Tetsuya Shiromizu for bringing this to our attention.}

\section{Conclusions}
\label{conclusions}

In this paper we have calculated the linearized gravitational field of a point particle on a Randall--Sundrum de Sitter brane of co-dimension 1 and radius $H^{-1}$, embedded in a 5D AdS bulk of radius $\ell$. This extends the work of Ref. \cite{GT} to the case where the 4D background spacetime is of constant curvature, rather than flat Minkowski.

In our calculation we worked at leading order in $H^2\ell^2$, and the result is in perfect agreement with the picture of a gauge/gravity correspondence, where 4D Einstein gravity is coupled to a CFT.
In the 4D description, the coefficient $\beta$ of the $R^2$ term vanishes, and the coefficient $c(\mu)$ of the Weyl-squared term is fixed by the contact terms of the flat-brane result, Eq.~\eqref{wilsonc}. With these values, the corrections of order $H^2 \ell^2$ to both Bardeen potentials agree in the two descriptions, with no adjustable parameters. \footnote{Note that the logarithmic dependence of the potentials on $\hat r$ is not due to a running of Newton's constant, which is not renormalized by the CFT, but to the running of the Weyl-squared coefficient $c(\mu)$. The normalization of the graviton zero mode~\cite{LMW} gives the coupling $G_\text{N} F^2$, with $F^2 = 1 + H^2\ell^2 \left[ \ln(2/H\ell) - \frac{1}{2} \right] + \mathcal{O}(H^4\ell^4)$. This redefinition absorbs the constant part $\ln(2/H\ell)$ of the logarithm, but not its dependence on $\hat r$.}

The local part of the effective action on a Randall-Sundrum brane has been considered in arbitrary dimension in Refs. \cite{KS02,BEL} (see also~\cite{Emparan:2020znc} for a three-dimensional brane). It takes the form of Einstein gravity supplemented by an infinite tower of higher-curvature terms. In four dimensions, the coefficient of the terms quadratic in curvature has a pole, which is expected to turn into a logarithm of the cut-off \cite{HHR, BEL}. The calculation presented here includes the local and non-local effects, removing the ambiguity in the finite part which accompanies this logarithm, through the explicit computation of the gravitational field of a point particle.

Interestingly, the matching given in Eq. \refeq{wilsonc} is implicit in Tanaka's analysis of tensor perturbations on a Friedmann--Lema\^itre--Robertson--Walker brane~\cite{Tanaka:2004ig}, where the effective equations obtained in the two pictures coincide when the renormalization scale is taken to be $\mu_\ell$. There, as in our case, the Weyl-squared coefficient contributes at order $H^2 \ell^2$, and not only through contact terms. The two calculations thus test the same matching in the tensor and scalar sectors, with consistent results.

Finally, we note that the agreement with \cite{froebverdaguer2016} relies on two features of our setup: the source is treated to linear order, and the CFT is in the conformal vacuum of a conformally flat background. Under these conditions, the response depends on the CFT only through its central charges, and it is insensitive to the strength of the coupling \cite{froebverdaguer2016, Frob:2013ht}. Neither condition holds for generic non-perturbative solutions on the brane, such as the case of black holes mentioned in the Introduction, where differences between weak and strong coupling are expected. Our results may serve as a benchmark for future work on non-linear, spherically symmetric solutions on a de Sitter brane, where such effects may be present.

Our calculation was carried out at leading order in $H^2 \ell^2$. The coefficients of the higher-curvature terms in \cite{KS02,BEL} have poles at $D = 4$ at all orders beyond Einstein–Hilbert, which are expected to turn into logarithms of the cut-off. Extending our calculation to higher orders in $H^2 \ell^2$ would determine the finite parts that accompany these logarithms, as done here at quadratic order, and would also allow a check of the leading logarithms that follow from iterating the CFT contribution. We leave this for future work.

\begin{acknowledgments}
J.G. is grateful for useful conversations with Roberto Emparan, Tetsuya Shiromizu, Jiro Soda and Takahiro Tanaka. We acknowledge the use of Claude and ChatGPT for assistance in calculations and minor edits, while the authors take full responsibility for the content and results presented here. M.B.F. acknowledges the support by the Deutsche Forschungsgemeinschaft (DFG, German Research Foundation) project no. 396692871 within the Emmy Noether grant CA1850/1-1, project no. 406116891 within the Research Training Group RTG 2522/1, and project no. 574438490.
J.G. and E.V. are partially supported by Projects MICIU/AEI/PID2022-136224NB-C22 and MICIU/AEI/PID2025-169343NB-C21,  by 2021-SGR00872 and 2025-SGR00746 funded by AGAUR.
funded by AGAUR, and by
the ``Center of Excellence Maria de Maeztu 2025-2029'' grant CEX2024-001451-M, funded
by MICIU/AEI/10.13039/501100011033. I.L. acknowledges support from MICIU under grant FPU25/05578.

\end{acknowledgments}

\appendix

\section{Bessel function identities}
\label{app:bessel}

In this appendix, we derive the action of the differential operator $\mathcal{D}^{(0)}_\zeta$~\eqref{eq:dzeta_expansion} on modified Bessel functions, which is necessary for the solution of the equations of motion~\eqref{eq:h0_eom} and~\eqref{eq:h2_eom}. We first compute
\begin{splitequation}
\label{eq:app_bessel_d0knu}
\mathcal{D}^{(0)}_\zeta \left[ \zeta^k \operatorname{K}_\nu\left( \ell \abs{\vec{p}} \zeta \right) \right] &= \frac{\ell^2 \vec{p}^2 \zeta^k + (k-\nu) (k-4-\nu) \zeta^{k-2}}{\ell^2} \operatorname{K}_\nu\left( \ell \abs{\vec{p}} \zeta \right) \\
&\quad- \frac{2 \ell \abs{\vec{p}} (k-2) \zeta^{k-1}}{\ell^2} \operatorname{K}_{\nu-1}\left( \ell \abs{\vec{p}} \zeta \right) \eqend{,}
\end{splitequation}
using the Bessel function derivative~\cite[Eq.~(10.6.6)]{dlmf}, and using the Bessel function identity~\cite[Eq.~(10.29.1)]{dlmf}
\begin{equation}
z \operatorname{K}_0(z) + 2 \operatorname{K}_1(z) - z \operatorname{K}_2(z) = 0 \eqend{,}
\end{equation}
we obtain a closed system of equations for $\nu = 1,2$:
\begin{splitequation}
\mathcal{D}^{(0)}_\zeta \left[ \zeta^k \operatorname{K}_2\left( \ell \abs{\vec{p}} \zeta \right) \right] &= \frac{\ell^2 \vec{p}^2 \zeta^k + (k-2) (k-6) \zeta^{k-2}}{\ell^2} \operatorname{K}_2\left( \ell \abs{\vec{p}} \zeta \right) \\
&\quad- \frac{2 \ell \abs{\vec{p}} (k-2) \zeta^{k-1}}{\ell^2} \operatorname{K}_1\left( \ell \abs{\vec{p}} \zeta \right) \eqend{,}
\end{splitequation}
\begin{splitequation}
\mathcal{D}^{(0)}_\zeta \left[ \zeta^k \operatorname{K}_1\left( \ell \abs{\vec{p}} \zeta \right) \right] &= \frac{\ell^2 \vec{p}^2 \zeta^k + (k+1) (k-3) \zeta^{k-2}}{\ell^2} \operatorname{K}_1\left( \ell \abs{\vec{p}} \zeta \right) \\
&\quad- \frac{2 \ell \abs{\vec{p}} (k-2) \zeta^{k-1}}{\ell^2} \operatorname{K}_2\left( \ell \abs{\vec{p}} \zeta \right) \eqend{.}
\end{splitequation}
In particular, we need
\begin{equations}[eq:app_bessel_zetaknu]
\begin{split}
\zeta^2 \operatorname{K}_2\left( \ell \abs{\vec{p}} \zeta \right) &= \mathcal{D}^{(0)}_\zeta \left[ \frac{\zeta^2}{\vec{p}^2} \operatorname{K}_2\left( \ell \abs{\vec{p}} \zeta \right) \right] \\
&= \left( \mathcal{D}^{(0)}_\zeta - \vec{p}^2 \right) \left[ - \frac{\ell \zeta^3}{2 \abs{\vec{p}}} \operatorname{K}_1\left( \ell \abs{\vec{p}} \zeta \right) - \frac{\zeta^2}{\vec{p}^2} \operatorname{K}_2\left( \ell \abs{\vec{p}} \zeta \right) \right] \eqend{,}
\end{split} \\
\begin{split}
\zeta^4 \operatorname{K}_2\left( \ell \abs{\vec{p}} \zeta \right) &= \mathcal{D}^{(0)}_\zeta \left[ \frac{\zeta^4}{\vec{p}^2} \operatorname{K}_2\left( \ell \abs{\vec{p}} \zeta \right) + \frac{12 \zeta^2}{\ell^2 (\vec{p}^2)^2} \operatorname{K}_2\left( \ell \abs{\vec{p}} \zeta \right) + \frac{4 \zeta^3}{\ell \abs{\vec{p}}^3} \operatorname{K}_1\left( \ell \abs{\vec{p}} \zeta \right) \right] \\
&= \left( \mathcal{D}^{(0)}_\zeta - \vec{p}^2 \right) \left[ - \frac{\ell \zeta^5}{6 \abs{\vec{p}}} \operatorname{K}_1\left( \ell \abs{\vec{p}} \zeta \right) + \frac{\zeta^3}{\ell \abs{\vec{p}}^3} \operatorname{K}_1\left( \ell \abs{\vec{p}} \zeta \right) - \frac{\zeta^4}{2 \vec{p}^2} \operatorname{K}_2\left( \ell \abs{\vec{p}} \zeta \right) \right] \eqend{,}
\end{split} \\
\begin{split}
\zeta^6 \operatorname{K}_2\left( \ell \abs{\vec{p}} \zeta \right) &= \mathcal{D}^{(0)}_\zeta \bigg[ \frac{8 \zeta^5}{\ell \abs{\vec{p}}^3} \operatorname{K}_1\left( \ell \abs{\vec{p}} \zeta \right) + \frac{96 \zeta^3}{\ell^3 \abs{\vec{p}}^5} \operatorname{K}_1\left( \ell \abs{\vec{p}} \zeta \right) + \frac{\zeta^6}{\vec{p}^2} \operatorname{K}_2\left( \ell \abs{\vec{p}} \zeta \right) \\
&\hspace{4em}+ \frac{48 \zeta^4}{\ell^2 \abs{\vec{p}}^4} \operatorname{K}_2\left( \ell \abs{\vec{p}} \zeta \right) + \frac{384 \zeta^2}{\ell^4 \abs{\vec{p}}^6} \operatorname{K}_2\left( \ell \abs{\vec{p}} \zeta \right) \bigg] \eqend{,}
\end{split} \\
\begin{split}
\zeta^3 \operatorname{K}_1\left( \ell \abs{\vec{p}} \zeta \right) &= \mathcal{D}^{(0)}_\zeta \left[ \frac{\zeta^3}{\vec{p}^2} \operatorname{K}_1\left( \ell \abs{\vec{p}} \zeta \right) + \frac{2 \zeta^2}{\ell \abs{\vec{p}}^3} \operatorname{K}_2\left( \ell \abs{\vec{p}} \zeta \right) \right] \\
&= \left( \mathcal{D}^{(0)}_\zeta - \vec{p}^2 \right) \left[ - \frac{\ell \zeta^4}{4 \abs{\vec{p}}} \operatorname{K}_2\left( \ell \abs{\vec{p}} \zeta \right) + \frac{\zeta^3}{2 \vec{p}^2} \operatorname{K}_1\left( \ell \abs{\vec{p}} \zeta \right) \right] \eqend{,}
\end{split} \\
\begin{split}
\zeta^5 \operatorname{K}_1\left( \ell \abs{\vec{p}} \zeta \right) &= \mathcal{D}^{(0)}_\zeta \bigg[ \frac{\zeta^5}{\vec{p}^2} \operatorname{K}_1\left( \ell \abs{\vec{p}} \zeta \right) + \frac{12 \zeta^3}{\ell^2 (\vec{p}^2)^2} \operatorname{K}_1\left( \ell \abs{\vec{p}} \zeta \right) + \frac{6 \zeta^4}{\ell \abs{\vec{p}}^3} \operatorname{K}_2\left( \ell \abs{\vec{p}} \zeta \right) \\
&\hspace{4em}+ \frac{48 \zeta^2}{\ell^3 \abs{\vec{p}}^5} \operatorname{K}_2\left( \ell \abs{\vec{p}} \zeta \right) \bigg] \eqend{,}
\end{split} \\
0 &= \left( \mathcal{D}^{(0)}_\zeta - \vec{p}^2 \right) \left[ \zeta^2 \operatorname{K}_2\left( \ell \abs{\vec{p}} \zeta \right) \right] \eqend{.} \label{eq:app_bessel_zetaknu_e}
\end{equations}
We note that the same relations hold for the second modified Bessel function $\operatorname{I}_\nu$. Lastly, we calculate
\begin{equation}
\mathcal{D}^{(0)}_\zeta \zeta^k = \frac{k (k-4)}{\ell^2} \zeta^{k-2} \eqend{,}
\end{equation}
which we will need in the form
\begin{equation}
\label{eq:app_bessel_d0poly}
\mathcal{D}^{(0)}_\zeta \zeta^4 = 0 \eqend{,} \quad - \frac{\ell^2}{4}\mathcal{D}^{(0)}_\zeta  \zeta^2 = 1 \eqend{,} \quad \mathcal{D}^{(0)}_\zeta 1 = 0 \eqend{.}
\end{equation}

\section{Solution for \texorpdfstring{$\Delta$}{Δ}, \texorpdfstring{$\Sigma$}{Σ} and \texorpdfstring{$\Xi$}{Ξ} at order \texorpdfstring{$H^2$}{H2}}
\label{app:solh2}

To obtain the solution of the equations of motion~\eqref{eq:h2_eom}, we first have to calculate the source terms that appear on the right-hand side. For this, we use that
\begin{splitequation}
\label{eq:rdr_fourier}
\hat{r} \partial_{\hat{r}} \int f(\abs{\vec{p}}) \mathe^{\mathi \vec{p} \hat{\vec{x}}} \frac{\total^3 p}{(2\pi)^3} &= \mathi \int f(\abs{\vec{p}}) p_i \hat{x}^i \mathe^{\mathi \vec{p} \hat{\vec{x}}} \frac{\total^3 p}{(2\pi)^3} = \int f(\abs{\vec{p}}) p_i \frac{\partial}{\partial p_i} \mathe^{\mathi \vec{p} \hat{\vec{x}}} \frac{\total^3 p}{(2\pi)^3} \\
&= - \int\left[ \left( p_i \frac{\partial}{\partial p_i} + 3 \right) f(\abs{\vec{p}})\right] \mathe^{\mathi \vec{p} \hat{\vec{x}}} \frac{\total^3 p}{(2\pi)^3} \\
&= - \int \left[\left( \abs{\vec{p}} \partial_{\abs{\vec{p}}} + 3 \right) f(\abs{\vec{p}})\right] 
\mathe^{\mathi \vec{p} \hat{\vec{x}}} \frac{\total^3 p}{(2\pi)^3} \eqend{,}
\end{splitequation}
and that
\begin{equation}
\hat{r}^2 \hat{\laplace} = \left( \hat{r} \partial_{\hat{r}} \right)^2 + \hat{r} \partial_{\hat{r}} \eqend{.}
\end{equation}
Using the solutions~\eqref{eq:tildesigma0_sol}, \eqref{eq:tildedelta0_sol}, \eqref{eq:tildexi0_sol} with the functions~\eqref{eq:tildesigma0_f1} and~\eqref{eq:tildedelta0_f3} at order $H^0$ and the formula~\cite[Eq.~(10.29.4)]{dlmf} for derivatives of modified Bessel functions, it then follows that
\begin{splitequation}
&\left( \mathcal{D}_\zeta^{(1)} - \hat{r}^2 \hat{\laplace} + 2 \hat{r} \partial_{\hat{r}} + 2 \right) \Sigma^{(0)} \\
&\quad= \int \frac{4 \pi G_{(5)} \ell m}{\operatorname{K}_1\left( \ell \abs{\vec{p}} \right)^2} \Big[ 5 \operatorname{K}_1\left( \ell \abs{\vec{p}} \right) + 2 \ell \abs{\vec{p}} \operatorname{K}_2\left( \ell \abs{\vec{p}} \right) \Big] \zeta^3 \operatorname{K}_1\left( \ell \abs{\vec{p}} \zeta \right) \mathe^{\mathi \vec{p} \hat{\vec{x}}} \frac{\total^3 p}{(2\pi)^3} \\
&\qquad+ \int \frac{2 \pi G_{(5)} \ell m}{\ell \abs{\vec{p}} \operatorname{K}_1\left( \ell \abs{\vec{p}} \right)^3} \bigg[ \Big( 4 \operatorname{K}_1\left( \ell \abs{\vec{p}} \right)^2 + 6 \ell \abs{\vec{p}} \operatorname{K}_1\left( \ell \abs{\vec{p}} \right) \operatorname{K}_2\left( \ell \abs{\vec{p}} \right) - 4 \ell^2 \vec{p}^2 \operatorname{K}_2\left( \ell \abs{\vec{p}} \right)^2 \Big) \zeta^2 \\
&\hspace{8em}+ 3 \ell^2 \vec{p}^2 \operatorname{K}_1\left( \ell \abs{\vec{p}} \right)^2 (1-\zeta^2) \zeta^2 \bigg] \operatorname{K}_2\left( \ell \abs{\vec{p}} \zeta \right) \mathe^{\mathi \vec{p} \hat{\vec{x}}} \frac{\total^3 p}{(2\pi)^3} \eqend{,}
\end{splitequation}
and
\begin{splitequation}
&\left( \hat{r}^2 \hat{\laplace} + \hat{r} \partial_{\hat{r}} \right) \Sigma^{(0)} - \left( \mathcal{D}_\zeta^{(1)} + 2 \right) \Delta^{(0)} \\
&\quad= - 8 \pi G_{(5)} \ell m \int \frac{\ell \abs{\vec{p}} \operatorname{K}_2\left( \ell \abs{\vec{p}} \right)}{\operatorname{K}_1\left( \ell \abs{\vec{p}} \right)^2} \zeta^3 \operatorname{K}_1\left( \ell \abs{\vec{p}} \zeta \right) \mathe^{\mathi \vec{p} \hat{\vec{x}}} \frac{\total^3 p}{(2\pi)^3} + \int \frac{8 \pi G_{(5)} \ell m}{\ell^2 \vec{p}^2} \mathe^{\mathi \vec{p} \hat{\vec{x}}} \frac{\total^3 p}{(2\pi)^3} \\
&\qquad+ \int \frac{4 \pi G_{(5)} \ell m}{\ell \abs{\vec{p}} \operatorname{K}_1\left( \ell \abs{\vec{p}} \right)^3} \bigg[ \Big( 3 \operatorname{K}_1\left( \ell \abs{\vec{p}} \right)^2 - 6 \ell \abs{\vec{p}} \operatorname{K}_1\left( \ell \abs{\vec{p}} \right) \operatorname{K}_2\left( \ell \abs{\vec{p}} \right) + 2 \ell^2 \vec{p}^2 \operatorname{K}_2\left( \ell \abs{\vec{p}} \right)^2 \Big) \zeta^2 \\
&\hspace{8em}- \ell^2 \vec{p}^2 (1-\zeta^2) \zeta^2 \operatorname{K}_1\left( \ell \abs{\vec{p}} \right)^2 \bigg] \operatorname{K}_2\left( \ell \abs{\vec{p}} \zeta \right) \mathe^{\mathi \vec{p} \hat{\vec{x}}} \frac{\total^3 p}{(2\pi)^3} \eqend{.}
\end{splitequation}

Using the identities~\eqref{eq:app_bessel_zetaknu}, we can then solve the equations~\eqref{eq:h2_eom}. The solution for $\Sigma^{(1)}$ that solves the junction condition and vanishes far from the brane reads
\begin{splitequation}
\label{eq:tildesigma1_sol}
\tilde{\Sigma}^{(1)} &= \frac{\pi G_{(5)} \ell^2 m}{\abs{\vec{p}} \operatorname{K}_1\left( \ell \abs{\vec{p}} \right)^3} \Big[ 3 \ell \abs{\vec{p}} \operatorname{K}_1\left( \ell \abs{\vec{p}} \right)^2 + 2 \operatorname{K}_1\left( \ell \abs{\vec{p}} \right) \operatorname{K}_2\left( \ell \abs{\vec{p}} \right) - 4 \ell \abs{\vec{p}} \operatorname{K}_2\left( \ell \abs{\vec{p}} \right)^2 \Big] \zeta^3 \operatorname{K}_1\left( \ell \abs{\vec{p}} \zeta \right) \\
&\quad- \frac{\pi G_{(5)} \ell^3 m}{\operatorname{K}_1\left( \ell \abs{\vec{p}} \right)} \zeta^5 \operatorname{K}_1\left( \ell \abs{\vec{p}} \zeta \right) + \frac{2 \pi G_{(5)} \ell m}{\vec{p}^2 \operatorname{K}_1\left( \ell \abs{\vec{p}} \right)^3} \bigg[ 2 \ell \abs{\vec{p}} \operatorname{K}_1\left( \ell \abs{\vec{p}} \right)^2 - 7 \ell \abs{\vec{p}} \operatorname{K}_2\left( \ell \abs{\vec{p}} \right)^2 \\
&\hspace{4em} + \left( 6 - 2 \ell^2 \vec{p}^2 \right) \operatorname{K}_1\left( \ell \abs{\vec{p}} \right) \operatorname{K}_2\left( \ell \abs{\vec{p}} \right) + 2 \ell^2 \abs{\vec{p}}^2 \frac{\operatorname{K}_2\left( \ell \abs{\vec{p}} \right)^3}{\operatorname{K}_1\left( \ell \abs{\vec{p}} \right)} \bigg] \zeta^2 \operatorname{K}_2\left( \ell \abs{\vec{p}} \zeta \right) \\
&\quad+ \frac{2 \pi G_{(5)} \ell^2 m}{\abs{\vec{p}} \operatorname{K}_1\left( \ell \abs{\vec{p}} \right)^3} \Big[ \operatorname{K}_1\left( \ell \abs{\vec{p}} \right)^2 + \ell \abs{\vec{p}} \operatorname{K}_1\left( \ell \abs{\vec{p}} \right) \operatorname{K}_2\left( \ell \abs{\vec{p}} \right) \Big] \zeta^4 \operatorname{K}_2\left( \ell \abs{\vec{p}} \zeta \right) \eqend{,} \raisetag{2.2em}
\end{splitequation}
and the solution for $\Delta^{(1)}$ (imposing the junction condition) is given by
\begin{splitequation}
\label{eq:tildedelta1_sol}
\tilde{\Delta}^{(1)} &= 
- \frac{2 \pi G_{(5)} \ell m}{\vec{p}^2} \zeta^2 + f_7(\vec{p}) \raisetag{2em}\\
&+\frac{8 \pi G_{(5)} \ell m}{\vec{p}^2 \operatorname{K}_1\left( \ell \abs{\vec{p}} \right)^2} [ 2 \operatorname{K}_1\left( \ell \abs{\vec{p}} \right) - \ell \abs{\vec{p}} \operatorname{K}_2\left( \ell \abs{\vec{p}} \right) ] \zeta^3 \operatorname{K}_1\left( \ell \abs{\vec{p}} \zeta \right)] + \frac{4 \pi G_{(5)} \ell^2 m}{\abs{\vec{p}} \operatorname{K}_1\left( \ell \abs{\vec{p}} \right)} \zeta^4 \operatorname{K}_2\left( \ell \abs{\vec{p}} \zeta \right) \\
&\quad+ \frac{4 \pi G_{(5)} m}{\abs{\vec{p}}^3 \operatorname{K}_1\left( \ell \abs{\vec{p}} \right)^3} \bigg[ \left( 15 - \ell^2 \vec{p}^2 \right) \operatorname{K}_1\left( \ell \abs{\vec{p}} \right)^2 - 10 \ell \abs{\vec{p}} \operatorname{K}_1\left( \ell \abs{\vec{p}} \right) \operatorname{K}_2\left( \ell \abs{\vec{p}} \right) \\
&\hspace{4em}+ 2 \ell^2 \vec{p}^2 \operatorname{K}_2\left( \ell \abs{\vec{p}} \right)^2 \bigg] \zeta^2 \operatorname{K}_2\left( \ell \abs{\vec{p}} \zeta \right) \eqend{,}
\end{splitequation}
with an undetermined function $f_7$. To determine this function, we have again to solve the equation for $\Xi^{(1)}$, which has a source term
\begin{splitequation}
&\frac{1}{3} \tilde{\Sigma}^{(1)} + \frac{2}{3} \tilde{\Delta}^{(1)} - \mathcal{D}^{(1)}_\zeta \tilde{\Xi}^{(0)} \\
&\quad= - \frac{\pi G_{(5)} \ell^3 m}{3 \operatorname{K}_1\left( \ell \abs{\vec{p}} \right)} \zeta^5 \operatorname{K}_1\left( \ell \abs{\vec{p}} \zeta \right) + \frac{\pi G_{(5)} \ell m}{3 \vec{p}^2 \operatorname{K}_1\left( \ell \abs{\vec{p}} \right)^3} \bigg[ 3 \left( 8 + \ell^2 \vec{p}^2 \right) \operatorname{K}_1\left( \ell \abs{\vec{p}} \right)^2 - 4 \ell^2 \vec{p}^2 \operatorname{K}_2\left( \ell \abs{\vec{p}} \right)^2 \\
&\hspace{4em}- 14 \ell \abs{\vec{p}} \operatorname{K}_1\left( \ell \abs{\vec{p}} \right) \operatorname{K}_2\left( \ell \abs{\vec{p}} \right) \bigg] \zeta^3 \operatorname{K}_1\left( \ell \abs{\vec{p}} \zeta \right) + \frac{4 \pi G_{(5)} \ell m}{3 \vec{p}^2} + \frac{2}{3} f_7(\vec{p}) \\
&\qquad+ \frac{2 \pi G_{(5)} \ell^2 m}{3 \abs{\vec{p}} \operatorname{K}_1\left( \ell \abs{\vec{p}} \right)^2} \Big[ 6 \operatorname{K}_1\left( \ell \abs{\vec{p}} \right) + \ell \abs{\vec{p}} \operatorname{K}_2\left( \ell \abs{\vec{p}} \right) \Big] \zeta^4 \operatorname{K}_2\left( \ell \abs{\vec{p}} \zeta \right) \\
&\qquad+ \frac{2 \pi G_{(5)} m}{3 \abs{\vec{p}}^3 \operatorname{K}_1\left( \ell \abs{\vec{p}} \right)^3} \bigg[ 3 \left( 20 - \ell^2 \vec{p}^2 \right) \operatorname{K}_1\left( \ell \abs{\vec{p}} \right)^2 - 2 \ell \abs{\vec{p}} \left( 17 + \ell^2 \vec{p}^2 \right) \operatorname{K}_1\left( \ell \abs{\vec{p}} \right) \operatorname{K}_2\left( \ell \abs{\vec{p}} \right) \\
&\hspace{4em}+ \ell^2 \vec{p}^2 \operatorname{K}_2\left( \ell \abs{\vec{p}} \right)^2 + 2 \ell^2 \ell \abs{\vec{p}} \abs{\vec{p}}^2 \frac{\operatorname{K}_2\left( \ell \abs{\vec{p}} \right)^3}{\operatorname{K}_1\left( \ell \abs{\vec{p}} \right)} \bigg] \zeta^2 \operatorname{K}_2\left( \ell \abs{\vec{p}} \zeta \right) \eqend{,} \raisetag{2em}
\end{splitequation}
and the solution (including the junction condition) is
\begin{splitequation}
\label{eq:tildexi1_sol}
\tilde\Xi^{(1)} &=- \left(\frac{\pi G_{(5)} \ell^3 m}{3 \vec{p}^2} + \frac{\ell^2}{6} f_7(\vec{p})\right) \zeta^2 + \left[ \frac{\pi G_{(5)} \ell m}{6 (\vec{p}^2)^2} \left( 12 + \ell^2 \vec{p}^2 \right) + \frac{\ell^2}{12} f_7(\vec{p}) \right] \zeta^4 + f_8(\vec{p}) \\
&\quad- \frac{\pi G_{(5)} \ell^3 m}{3 \vec{p}^2 \operatorname{K}_1\left( \ell \abs{\vec{p}} \right)} \zeta^5 \operatorname{K}_1\left( \ell \abs{\vec{p}} \zeta \right) + \frac{\pi G_{(5)} \ell m}{3 (\vec{p}^2)^2 \operatorname{K}_1\left( \ell \abs{\vec{p}} \right)^3} \bigg[ 3 \left( 20 + \ell^2 \vec{p}^2 \right) \operatorname{K}_1\left( \ell \abs{\vec{p}} \right)^2 \\
&\hspace{4em}- 6 \ell \abs{\vec{p}} \operatorname{K}_1\left( \ell \abs{\vec{p}} \right) \operatorname{K}_2\left( \ell \abs{\vec{p}} \right) - 4 \ell^2 \vec{p}^2 \operatorname{K}_2\left( \ell \abs{\vec{p}} \right)^2 \bigg] \zeta^3 \operatorname{K}_1\left( \ell \abs{\vec{p}} \zeta \right) \\
&\quad+ \frac{2 \pi G_{(5)} \ell^2 m}{3 \abs{\vec{p}}^3 \operatorname{K}_1\left( \ell \abs{\vec{p}} \right)^2} \Big[ 3 \operatorname{K}_1\left( \ell \abs{\vec{p}} \right) + \ell \abs{\vec{p}} \operatorname{K}_2\left( \ell \abs{\vec{p}} \right) \Big] \zeta^4 \operatorname{K}_2\left( \ell \abs{\vec{p}} \zeta \right) \\
&\quad+ \frac{2 \pi G_{(5)} m}{3 \abs{\vec{p}}^5 \operatorname{K}_1\left( \ell \abs{\vec{p}} \right)^3} \bigg[ 132 \operatorname{K}_1\left( \ell \abs{\vec{p}} \right)^2 - 2 \ell \abs{\vec{p}} \left( 18 + \ell^2 \vec{p}^2 \right) \operatorname{K}_1\left( \ell \abs{\vec{p}} \right) \operatorname{K}_2\left( \ell \abs{\vec{p}} \right) \\
&\hspace{4em}- 3 \ell^2 \vec{p}^2 \operatorname{K}_2\left( \ell \abs{\vec{p}} \right)^2 + 2 \ell^3 \abs{\vec{p}}^3 \frac{\operatorname{K}_2\left( \ell \abs{\vec{p}} \right)^3}{\operatorname{K}_1\left( \ell \abs{\vec{p}} \right)} \bigg] \zeta^2 \operatorname{K}_2\left( \ell \abs{\vec{p}} \zeta \right) \eqend{,}
\raisetag{2em}
\end{splitequation}
Since $\mathcal{D}^{(0)}_\zeta \zeta^4 = 0$, the coefficient of $\zeta^4$ in the first line of Eq.~\eqref{eq:tildexi1_sol} is not determined by the equation of motion for $\Xi^{(1)}$, and the junction condition only relates it to $f_7$. 
At order $H^2$, however, this coefficient is fixed by the trace equation~\eqref{eq:trace_eq}. This is calculated in Appendix~ \ref{appendixf7}, which yields the result
\begin{equation}
\label{eq:tildedelta1_f7}
f_7(\vec{p}) = - \frac{24\pi G_{(5)}m}{\ell (\vec{p}^2)^2} \eqend{.}
\end{equation}
We have checked explicitly that with the above determination, Eq. \eqref{eq:mom_eq} is also satisfied.

\section{Solutions for \texorpdfstring{$\Xi_0$}{Xi0}}
\label{app:xi0}

At lowest order $\bigo{H^0}$, we have to solve
\begin{splitequation}
\mathcal{D}^{(0)}_\zeta \Xi_0^{(0)} &= \frac{2}{3} \hat{r} \partial_{\hat{r}} \Delta^{(0)} - \frac{5}{3} \hat{r} \partial_{\hat{r}} \Sigma^{(0)} - 2 \Sigma^{(0)} \\
&= \frac{4 \pi G_{(5)} \ell m}{3} \int \bigg[ \frac{2}{\ell^2 \vec{p}^2} + 5 \zeta^2 \frac{\operatorname{K}_2\left( \ell \abs{\vec{p}} \right)}{\operatorname{K}_1\left( \ell \abs{\vec{p}} \right)^2} \operatorname{K}_2\left( \ell \abs{\vec{p}} \zeta \right) - 11 \zeta^2 \frac{\operatorname{K}_2\left( \ell \abs{\vec{p}} \zeta \right)}{\ell \abs{\vec{p}} \operatorname{K}_1\left( \ell \abs{\vec{p}} \right)} \\
&\hspace{7em}- 5 \zeta^3 \frac{\operatorname{K}_1\left( \ell \abs{\vec{p}} \zeta \right)}{\operatorname{K}_1\left( \ell \abs{\vec{p}} \right)} \bigg] \mathe^{\mathi \vec{p} \hat{\vec{x}}} \frac{\total^3 p}{(2\pi)^3} \eqend{,}
\end{splitequation}
where we used the solution~\eqref{eq:tildesigma0_sol}, \eqref{eq:tildesigma0_f1} for $\tilde{\Sigma}^{(0)}$ and \eqref{eq:tildedelta0_sol}, \eqref{eq:tildedelta0_f3} for $\tilde{\Delta}^{(0)}$ and the relation~\eqref{eq:rdr_fourier} to compute the source terms, again with the derivative~\cite[Eq.~(10.6.6)]{dlmf} and the identity~\cite[Eq.~(10.29.1)]{dlmf} for modified Bessel functions. Using the relations~\eqref{eq:app_bessel_zetaknu}, we then obtain the solution
\begin{splitequation}
\label{eq:utbC2}
\Xi_0^{(0)}(\zeta,\hat{\vec{x}}) &= \frac{4 \pi G_{(5)} \ell m}{3} \int \bigg[ - \frac{\zeta^2}{2 \vec{p}^2} + g_1(\vec{p}) + g_2(\vec{p}) \zeta^4 - \frac{5 \zeta^3}{\vec{p}^2 \operatorname{K}_1\left( \ell \abs{\vec{p}} \right)} \operatorname{K}_1\left( \ell \abs{\vec{p}} \zeta \right) \\
&\hspace{7em}+ \frac{5 \zeta^2 \operatorname{K}_2\left( \ell \abs{\vec{p}} \right)}{\vec{p}^2 \operatorname{K}_1\left( \ell \abs{\vec{p}} \right)^2} \operatorname{K}_2\left( \ell \abs{\vec{p}} \zeta \right) - \frac{21 \zeta^2}{\ell \abs{\vec{p}}^3 \operatorname{K}_1\left( \ell \abs{\vec{p}} \right)} \operatorname{K}_2\left( \ell \abs{\vec{p}} \zeta \right) \bigg] \mathe^{\mathi \vec{p} \hat{\vec{x}}} \frac{\total^3 p}{(2\pi)^3} \eqend{,}
\end{splitequation}
where $g_1$ and $g_2$ are arbitrary functions. The junction condition~\eqref{eq:scalar_pert_bdy_hat} at the brane is fulfilled for $g_2 = 0$.

At order $\bigo{H^2}$, we have to solve
\begin{splitequation}
\mathcal{D}^{(0)}_\zeta \Xi_0^{(1)} &= \frac{2}{3} \hat{r} \partial_{\hat{r}} \Delta^{(1)} - \frac{5}{3} \hat{r} \partial_{\hat{r}} \Sigma^{(1)} - 2 \Sigma^{(1)} - \mathcal{D}^{(1)}_\zeta \Xi_0^{(0)} \\
&= \frac{\pi G_{(5)} \ell m}{3} \int \bigg[ { - \frac{4 \left( 12 + \ell^2 \vec{p}^2 \right)}{\ell^2 (\vec{p}^2)^2}} + \frac{\zeta^3 [ 96 - ( 17 + 21 \zeta^2 ) \ell^2 \vec{p}^2 ]}{\vec{p}^2 \operatorname{K}_1\left( \ell \abs{\vec{p}} \right)} \operatorname{K}_1\left( \ell \abs{\vec{p}} \zeta \right) \\
&\hspace{7em}- \operatorname{K}_2\left( \ell \abs{\vec{p}} \right) \frac{5 \ell \zeta^3 [ 50 - 3 (5 - \zeta^2) \ell^2 \vec{p}^2 ]}{\abs{\vec{p}} \operatorname{K}_1\left( \ell \abs{\vec{p}} \right)^2} \operatorname{K}_1\left( \ell \abs{\vec{p}} \zeta \right) \\
&\hspace{7em}+ \operatorname{K}_2\left( \ell \abs{\vec{p}} \right)^2 \frac{222 \zeta^3 \ell^2}{\operatorname{K}_1\left( \ell \abs{\vec{p}} \right)^3} \operatorname{K}_1\left( \ell \abs{\vec{p}} \zeta \right) - \operatorname{K}_2\left( \ell \abs{\vec{p}} \right)^3 \frac{80 \zeta^3 \ell^3 \abs{\vec{p}}}{\operatorname{K}_1\left( \ell \abs{\vec{p}} \right)^4} \operatorname{K}_1\left( \ell \abs{\vec{p}} \zeta \right) \\
&\hspace{7em}+ \frac{\zeta^2 [ 360 - 2 (85 - 18 \zeta^2) \ell^2 \vec{p}^2 + 5 (1-\zeta^2) (4-\zeta^2) \ell^4 \abs{\vec{p}}^4 ]}{\ell \abs{\vec{p}}^3 \operatorname{K}_1\left( \ell \abs{\vec{p}} \right)} \operatorname{K}_2\left( \ell \abs{\vec{p}} \zeta \right) \\
&\hspace{7em}- \operatorname{K}_2\left( \ell \abs{\vec{p}} \right) \frac{2 \zeta^2 [ 446 + \left( 28 \zeta^2 - 137 \right) \ell^2 \vec{p}^2 ]}{\vec{p}^2 \operatorname{K}_1\left( \ell \abs{\vec{p}} \right)^2} \operatorname{K}_2\left( \ell \abs{\vec{p}} \zeta \right) \\
&\hspace{7em}- \operatorname{K}_2\left( \ell \abs{\vec{p}} \right)^3 \frac{462 \zeta^2 \ell^2}{\operatorname{K}_1\left( \ell \abs{\vec{p}} \right)^4} \operatorname{K}_2\left( \ell \abs{\vec{p}} \zeta \right) + \operatorname{K}_2\left( \ell \abs{\vec{p}} \right)^4 \frac{80 \zeta^2 \ell^3 \abs{\vec{p}}}{\operatorname{K}_1\left( \ell \abs{\vec{p}} \right)^5} \operatorname{K}_2\left( \ell \abs{\vec{p}} \zeta \right) \\
&\hspace{7em}+ \operatorname{K}_2\left( \ell \abs{\vec{p}} \right)^2 \frac{2 \zeta^2 \ell [ 483 + 10 ( 2 \zeta^2 - 5 ) \ell^2 \vec{p}^2 ]
}{\abs{\vec{p}} \operatorname{K}_1\left( \ell \abs{\vec{p}} \right)^3} \operatorname{K}_2\left( \ell \abs{\vec{p}} \zeta \right) \bigg] \mathe^{\mathi \vec{p} \hat{\vec{x}}} \frac{\total^3 p}{(2\pi)^3} \eqend{,}
\end{splitequation}
where we used the solutions~\eqref{eq:tildesigma1_sol}, \eqref{eq:tildedelta1_sol} and~\eqref{eq:tildedelta1_f7} for $\tilde{\Sigma}^{(1)}$ and $\tilde{\Delta}^{(1)}$, the relation~\eqref{eq:rdr_fourier} and the explicit form of $\mathcal{D}^{(1)}_\zeta$~\eqref{eq:dzeta_expansion} to compute the source terms. Using the relations~\eqref{eq:app_bessel_zetaknu}, we then obtain the solution
\begin{splitequation}
\label{eq:d2}
\Xi_0^{(1)} &= \frac{\pi G_{(5)} \ell m}{3} \int \bigg[ {\frac{\left( 12 + \ell^2 \vec{p}^2 \right) \zeta^2}{(\vec{p}^2)^2}} + g_3(\vec{p}) + g_4(\vec{p}) \zeta^4 + \frac{5 \ell^3 \zeta^6}{\abs{\vec{p}} \operatorname{K}_1\left( \ell \abs{\vec{p}} \right)} \operatorname{K}_2\left( \ell \abs{\vec{p}} \zeta \right) \\
&\hspace{7em}+ \frac{1}{\abs{\vec{p}}^3 \operatorname{K}_1\left( \ell \abs{\vec{p}} \right)^3} \bigg[ 25 \ell ( 6 - \ell^2 \abs{\vec{p}}^2 ) \operatorname{K}_1\left( \ell \abs{\vec{p}} \right)^2 - 146 \ell^2 \abs{\vec{p}} \operatorname{K}_1\left( \ell \abs{\vec{p}} \right) \operatorname{K}_2\left( \ell \abs{\vec{p}} \right) \\
&\hspace{15em}+ 40 \ell^3 \vec{p}^2 \operatorname{K}_2\left( \ell \abs{\vec{p}} \right)^2 \bigg] \zeta^4 \operatorname{K}_2\left( \ell \abs{\vec{p}} \zeta \right) \\
&\hspace{7em}+ \frac{1}{\ell \abs{\vec{p}}^5 \operatorname{K}_1\left( \ell \abs{\vec{p}} \right)^5} \bigg[ 4 ( 474 - 126 \ell^2 \vec{p}^2 + 5 \ell^4 \abs{\vec{p}}^4 ) \operatorname{K}_1\left( \ell \abs{\vec{p}} \right)^4 \\
&\hspace{15em}- 8 ( 348 - 53 \ell^2 \vec{p}^2 ) \ell \abs{\vec{p}} \operatorname{K}_1\left( \ell \abs{\vec{p}} \right)^3 \operatorname{K}_2\left( \ell \abs{\vec{p}} \right) \\
&\hspace{15em}+ 10( 189 - 10 \ell^2 \vec{p}^2 ) \ell^2 \vec{p}^2 \operatorname{K}_1\left( \ell \abs{\vec{p}} \right)^2 \operatorname{K}_2\left( \ell \abs{\vec{p}} \right)^2 \\
&\hspace{15em}- 622 \ell^3 \abs{\vec{p}}^3 \operatorname{K}_1\left( \ell \abs{\vec{p}} \right) \operatorname{K}_2\left( \ell \abs{\vec{p}} \right)^3 \\
&\hspace{15em}+ 80 \ell^4 \abs{\vec{p}}^4 \operatorname{K}_2\left( \ell \abs{\vec{p}} \right)^4 \bigg] \zeta^2 \operatorname{K}_2\left( \ell \abs{\vec{p}} \zeta \right) \\
&\hspace{7em}+ \frac{\ell^2}{\abs{\vec{p}}^2 \operatorname{K}_1\left( \ell \abs{\vec{p}} \right)^2} \bigg[ 19 \operatorname{K}_1\left( \ell \abs{\vec{p}} \right) - 15 \ell \abs{\vec{p}} \operatorname{K}_2\left( \ell \abs{\vec{p}} \right) \bigg] \zeta^5 \operatorname{K}_1\left( \ell \abs{\vec{p}} \zeta \right) \\
&\hspace{7em}+ \frac{1}{\abs{\vec{p}}^4 \operatorname{K}_1\left( \ell \abs{\vec{p}} \right)^4} \bigg[ 117 ( 4 - \ell^2 \vec{p}^2 ) \operatorname{K}_1\left( \ell \abs{\vec{p}} \right)^3 \\
&\hspace{15em}- 3 \ell [ 218 - 25 \ell^2 \vec{p}^2 ] \abs{\vec{p}} \operatorname{K}_1\left( \ell \abs{\vec{p}} \right)^2 \operatorname{K}_2\left( \ell \abs{\vec{p}} \right) \\
&\hspace{15em}+ 382 \ell^2 \abs{\vec{p}}^2 \operatorname{K}_1\left( \ell \abs{\vec{p}} \right) \operatorname{K}_2\left( \ell \abs{\vec{p}} \right)^2 \\
&\hspace{15em}- 80 \ell^3 \abs{\vec{p}}^3 \operatorname{K}_2\left( \ell \abs{\vec{p}} \right)^3 \bigg] \zeta^3 \operatorname{K}_1\left( \ell \abs{\vec{p}} \zeta \right) \bigg] \mathe^{\mathi \vec{p} \hat{\vec{x}}} \frac{\total^3 p}{(2\pi)^3} \eqend{,} \raisetag{15.5em}
\end{splitequation}
where $g_3$ and $g_4$ are arbitrary functions. 
The junction condition~\eqref{eq:scalar_pert_bdy_hat} at the brane is fulfilled for $g_4 = - \ell^2/(2 \vec{p}^2)$. 

\section{The trace equation}
\label{appendixf7}

We start from~\eqref{eq:trace_eq}:
\begin{equation}
\left[ \zeta \partial_\zeta^2 + \left(1+2\zeta\partial_\zeta\ln\Omega\right)\partial_\zeta\right] h = 0 \eqend{.}
\end{equation}
Multiplying by $\Omega^2$, we can rewrite this equation as a total derivative:
\begin{equation}
\label{eq:c2}
\partial_\zeta\left(\zeta\Omega^2\partial_\zeta h\right)=0 \eqend{.}
\end{equation}
Integrating with respect to $\zeta$ and solving for the derivative of the trace, we find
\begin{equation}
\partial_\zeta h=\frac{B(x^\mu)}{\zeta\Omega^2(\zeta)} \eqend{,}
\end{equation}
where $B(x^\mu)$ is independent of $\zeta$.

To determine the integration function, we take the trace of the junction condition \eqref{eq:boundary_condition_pert}, evaluated at the brane $\zeta=1$:
\begin{equation}
\left.\partial_\zeta h_{\mu\nu}\right\rvert_{\zeta=1} = - 8 \pi G_{(5)}\ell \left( T^\mathrm{M}_{\mu\nu} - \frac{1}{3} \gamma_{\mu\nu} T^\mathrm{M} \right) \eqend{,}
\end{equation}
where $T^\mathrm{M} = \gamma^{\alpha\beta} T^\mathrm{M}_{\alpha\beta}$. Contracting with $\gamma^{\mu\nu}$, and using $\Omega(1)=1$, our integrated bulk equation implies
\begin{equation}
\label{Bfunction}
B(x^\mu)=\left.\partial_\zeta h\right\rvert_{\zeta=1} = \frac{8\pi G_{(5)}\ell}{3} T^\mathrm{M} \eqend{.}
\end{equation}
Consequently,
\begin{equation}
\partial_\zeta h=\frac{8\pi G_{(5)}\ell}{3\zeta\Omega^2} T^\mathrm{M} \eqend{.}
\end{equation}
For the point particle at rest at the spatial origin, \eqref{eq:point_particle_rest} gives $T^\mathrm{M}_{\mu\nu}=ma^{-1}\delta^0_\mu\delta^0_\nu\delta^{(3)}(\vec{x})$. Using $\gamma^{00}=-a^{-2}$ and the physical coordinates $\hat{\vec{x}}=a\vec{x}$, its trace becomes $T^\mathrm{M} = -ma^{-3}\delta^{(3)}(\vec{x}) = -m\delta^{(3)}(\hat{\vec{x}})$. The Fourier transform of this trace is $\widetilde{T}^\mathrm{M}(\vec{p})=-m$, using the Fourier convention of~\eqref{eq:fourier_convention}. We therefore find
\begin{equation}
\partial_\zeta\widetilde{h}(\vec{p},\zeta)=-\frac{8\pi G_{(5)}\ell m}{3\zeta\Omega^2(\zeta)} \eqend{,}
\end{equation}
and using Eq. \eqref{eq:background_omega_zeta}, we can now integrate to find the trace of the metric perturbation:
\begin{equation}
\label{eq:hzeta}
\widetilde{h}(\vec{p},\zeta) = C_0(\vec{p})-\frac{8\pi G_{(5)}\ell m}{3}\left[\frac{\zeta^2}{2} + \frac{H^2\ell^2}{2}\left(\frac{\zeta^4}{4}-\frac{\zeta^2}{2}\right)\right] + \bigo{H^4} \eqend{,}
\end{equation}
where $C_0(\vec{p})$ is an integration function.
Now we can express the trace $h$ in terms of the four scalar modes $\Sigma$, $\Delta$, $\Xi$ and $\Xi_0$.

The trace of~\eqref{eq:pert_in_scalar} is
\begin{equation}
h=-2\left(-\Sigma+\frac{4}{3}(\Sigma-\Delta-3H^2\Xi_0)-\partial_0(Ha^{-1}\Xi_0)+a^{-2}\laplace\Xi\right) \eqend{.}
\end{equation}
Using $H=\dot{a}/a$ and $\hat{r}=ar$, we have $a^{-2}\laplace=\widehat\laplace$ and $\partial_0\Xi_0=Ha \hat{r} \partial_{\hat{r}} \Xi_0$, hence
\begin{equation}
h = 2 \left(\frac{1}{3}\Sigma-\frac{4}{3}\Delta+\widehat\laplace\Xi-H^2(3+\hat{r} \partial_{\hat{r}})\Xi_0\right) \eqend{.}
\end{equation}
Under the spatial Fourier transform using $\widehat\laplace\to-\vec{p}^2$ and $\hat{r} \partial_{\hat{r}} \to-(3+\vec{p}\partial_\vec{p})$, the contribution up to order $H^2$ is
\begin{equations}
\widetilde h^{(0)} &= 2\left(\frac{1}{3}\widetilde\Sigma^{(0)}-\frac{4}{3}\widetilde\Delta^{(0)}-\vec{p}^2\widetilde\Xi^{(0)}\right) \eqend{,} \\
\widetilde h^{(1)} &= 2\left(\frac{1}{3}\widetilde\Sigma^{(1)}-\frac{4}{3}\widetilde\Delta^{(1)}-\vec{p}^2\widetilde\Xi^{(1)}+\vec{p}\partial_\vec{p}\widetilde\Xi_0^{(0)}\right) \eqend{,}
\end{equations}
where we recall that $\widetilde h = \widetilde h^{(0)} + H^2\widetilde h ^{(1)}$.

To determine the coefficients $f_3(\vec{p})$ and $f_5(\vec{p})$ we now substitute the solutions of Eq. \eqref{eq:tildesigma0_sol}, Eq.\eqref{eq:tildedelta0_sol}, Eq. \eqref{eq:tildexi0_sol}. Since we know that the terms including Bessel functions cancel out from the result of Eq. \eqref{eq:hzeta}, we will display the terms which are polynomial in $\zeta$. Also, Eq. \eqref{eq:trace_eq} only contains derivatives with respect to $\zeta$, so the integration functions dependent on $\vec{p}$ will not be determined by that expression. Denoting the polynomial part by a subscript $\mathrm{pol}$, these expressions are
\begin{equations}
\widetilde\Sigma^{(0)}_{\mathrm{(pol)}} &= 0 \eqend{,} \\
\widetilde\Delta^{(0)}_{\mathrm{(pol)}} &= 0 \eqend{,} \\
\widetilde\Xi^{(0)}_{\mathrm{(pol)}} &= -\frac{\ell^2}{6} f_3(\vec{p})\zeta^2+f_5(\vec{p})\zeta^4 \eqend{.}
\end{equations}
Substituting into the trace expression we obtain
\begin{equation}
\widetilde h^{(0)}_{\mathrm{(pol)}}(\vec{p},\zeta)=\frac{\vec{p}^2\ell^2}{6}f_3(\vec{p})\zeta^2-\vec{p}^2f_5(\vec{p})\zeta^4 \eqend{.}
\end{equation}
Matching the coefficient of $\zeta^4$ with Eq. \eqref{eq:hzeta} we obtain
\begin{equation}
f_3(\vec{p}) = -\frac{4\pi G_{(5)}m}{\ell\vec{p}^2} \eqend{,} \qquad f_5(\vec{p})=0 \eqend{.}
\end{equation}
We are now ready to determine the coefficient $f_7(\vec{p})$.

Using the solutions of Eq. \eqref{eq:tildesigma1_sol}, Eq. \eqref{eq:tildedelta1_sol}, Eq. \eqref{eq:tildexi1_sol} and Eq. \eqref{eq:utbC2} and denoting the polynomial part by a subscript $\mathrm{pol}$, the expressions for the scalar modes at order $H^2$ are
\begin{equations}
\widetilde\Sigma^{(1)}_{\mathrm{(pol)}} &= 0 \eqend{,} \\
\widetilde\Delta^{(1)}_{\mathrm{(pol)}} &= -\frac{2\pi G_{(5)}\ell m}{\vec{p}^2}\zeta^2 \eqend{,} \\
\widetilde\Xi^{(1)}_{\mathrm{(pol)}} &= -\left(\frac{\pi G_{(5)}\ell m\ell^2}{3\vec{p}^2}+\frac{\ell^2}{6}f_7(\vec{p})\right)\zeta^2+\left[\frac{\pi G_{(5)}\ell m}{6\vec{p}^4}(12+\ell^2\vec{p}^2)+\frac{\ell^2}{12}f_7(\vec{p})\right]\zeta^4 \eqend{,} \\
\widetilde\Xi_{0\mathrm{(pol)}}^{(0)} &= -\frac{2\pi G_{(5)}\ell m}{3\vec{p}^2}\zeta^2 \eqend{.}
\end{equations}
Substituting into the trace expression we obtain
\begin{splitequation}
\widetilde h^{(1)}_{\mathrm{(pol)}}(\vec{p},\zeta) &= \left[\frac{8\pi G_{(5)}\ell m}{\vec{p}^2}+\frac{2\pi G_{(5)}\ell m\ell^2}{3}+\frac{\ell^2\vec{p}^2}{3}f_7(\vec{p})\right]\zeta^2 \\
&\quad-\left[\frac{\pi G_{(5)}\ell m}{3\vec{p}^2}(12+\ell^2\vec{p}^2)+\frac{\ell^2\vec{p}^2}{6}f_7(\vec{p})\right]\zeta^4 \eqend{.}
\end{splitequation}
Matching the coefficient of $\zeta^4$ with Eq. \eqref{eq:hzeta}
we obtain
\begin{equation}
f_7(\vec{p}) = -\frac{24\pi G_{(5)}m}{\ell(\vec{p}^2)^2} \eqend{.}
\end{equation}
The coefficient of $\zeta^2$ provides an independent check, since it also matches with Eq. \eqref{eq:hzeta} for the same form of the function $f_7$.

\section{Brane-bending gauge transformation}
\label{branebending}

Unlike the modified Bessel functions which decay exponentially, the polynomial terms grow towards large $\zeta$, so one may worry about regularity in the infrared. Such terms can in fact be eliminated by using a ``brane-bending'' gauge transformation, relating the Gaussian normal coordinates used in the main text to new coordinates in which the trace $h$ of the metric perturbation vanishes. 

From Eq. \eqref{eq:c2}, the trace in Gaussian normal coordinates is given by
\begin{equation}
\label{eq:trace_general}
h = A(\hat{\vec{x}}) + B(\hat{\vec{x}}) F(\zeta) \eqend{,} 
\end{equation}
where $B(x^\mu)$ is given in \eqref{Bfunction}, and
\begin{equation}
F(y)=\int_0^y \frac{\total \tilde y}{\Omega^2(\tilde y)} =
\frac{\ell}{2}\left[ \frac{\zeta^2-1}{1-\frac{H\ell}{2\zeta_0}(\zeta^2-1)}\right] \eqend{,}
\end{equation}
where we have used $\zeta_0^2-1=(2/H\ell) \zeta_0$.
Note that this is a rational function of $\zeta$, which means that the part of the solution given by the modified Bessel functions does not really contribute to the trace.

The bending of the brane~\cite{GT} is a bulk gauge mode generated by $\xi^y = \hat\xi^y(\hat{\vec{x}})$, together with $\xi^\mu = - F \gamma^{\mu\nu} \partial_\nu \hat\xi^y$, which, as we shall see, preserves $h_{y\mu} = 0$.
Such mode contributes additively to the metric scalar mode perturbations, and in particular it contributes to the trace. 
Indeed, it follows from Eqs. \eqref{lie} below, that up to a constant which can be changed by a four-dimensional gauge transformation, the trace is changed by $h = - 2 F (\Box + 4 H^2) \hat\xi^y$. Hence, if the rest of the perturbation is traceless (as in the Randall--Sundrum gauge of Ref.~\cite{GT}), comparison with~\eqref{Bfunction} gives 
\begin{equation}
\label{eq:branebending}
(\Box + 4 H^2) \hat\xi^y =(4 \pi G_{(5)}/3) \gamma^{\mu\nu} T^\text{M}_{\mu\nu} \eqend{,}
\end{equation}
which is the de Sitter version of the brane bending equation of Ref.~\cite{GT}, for the transformation that will bring us from the traceless gauge to Gaussian normal coordinates.

Let us now consider this gauge transformation in more detail, so we can pinpoint 
in more detail how to cancel the trace, together with the polynomial terms in the metric. Starting from the bulk metric~\eqref{eq:bulk_metric} with lapse function $N=1$, we take an infinitesimal coordinate transformation $x^M \to x^M-\xi^M$, where $\xi^M=(\xi^y,\xi^\mu)$ and $\xi^y$ is not assumed to vanish. At linear order, the change in the metric perturbation is given by the Lie derivative of the background metric:
\begin{equation}
\delta g_{MN} = \mathcal{L}_\xi \bar{g}_{MN} = \xi^P \partial_P g_{MN} + g_{PN} \partial_M \xi^P + g_{MP} \partial_N \xi^P \eqend{.}
\end{equation}
Using $g_{yy}=1$, $g_{y\mu}=0$ and $g_{\mu\nu}=\Omega^2(y)\gamma_{\mu\nu}$, we obtain
\begin{equations}[eq:e5]
\delta g_{yy} &= 2\partial_y\xi^y \eqend{,} \\
\delta g_{y\mu} &= \Omega^2a^2\eta_{\mu\rho}\partial_y\xi^\rho + \partial_\mu\xi^y \eqend{,} \\
\delta g_{\mu\nu} &= \Omega^2a^2\left(\eta_{\nu\rho}\partial_\mu\xi^\rho+\eta_{\mu\rho}\partial_\nu\xi^\rho+2\eta_{\mu\nu}\left(\partial_y \ln(\Omega)\xi^y+Ha\xi^0\right)\right) \eqend{.}
\end{equations}
We first impose $\delta g_{yy}=0$. This condition gives
\begin{equation}
\partial_y\xi^y=0 \eqend{,} \qquad \xi^y=\hat\xi^y(x^\mu) \eqend{.}
\end{equation}
We also impose $\delta g_{y\mu}=0$, which requires
\begin{equation}
\partial_y\xi^\mu=-\frac{1}{\Omega^2(y)}\gamma^{\mu\nu}\partial_\nu \hat\xi^y(x^\mu) \eqend{.}
\end{equation}
Integrating with respect to $y$, 
we have
\begin{equation}
\xi^\mu(x^\mu,y)=\epsilon^\mu(x^\mu)-F(y)\gamma^{\mu\nu}\partial_\nu \hat\xi^y(x^\mu) \eqend{.}
\end{equation}
We now consider a gauge vector belonging to the scalar sector, so that its components can be written as $\xi^\mu=(\xi^0,\partial^i\xi)$. Using the expression obtained for $\xi^\mu$, we find
\begin{equation}
\xi^0=\epsilon^0(x^\mu)+a^{-2}F(y)\partial_0\hat\xi^y(x^\mu) \eqend{,} \qquad \xi^i=\partial^i \xi \eqend{,}
\end{equation}
where we have defined $\xi \equiv \Omega^2\epsilon(x^\mu)-\Omega^{2}F(y)\hat\xi^y(x^\mu)$.

From Eq. \eqref{eq:e5},
\begin{equations}[lie]
\delta g_{00} &= -2\Omega^2a^2\left[\partial_0\xi^0+(\partial_y\ln\Omega)\hat\xi^y(x^\mu)+Ha\xi^0\right] \eqend{,} \\
\delta g_{0i} &= a^2\partial_i\left(a^{-2}\partial_0\xi-2Ha^{-1}\xi-\Omega^2\xi^0\right) \eqend{,} \\
\delta g_{ij} &= 2\partial_i\partial_j\xi+2\Omega^2a^2\delta_{ij}\left((\partial_y\ln\Omega)\hat\xi^y(x^\mu)+Ha\xi^0\right) \eqend{.}
\end{equations}
Note that $\delta g_{\mu\nu}=\Omega^2(y)\delta h_{\mu\nu}$.
On the other hand, using the decomposition of the metric perturbation in terms of the scalar modes given in~\eqref{eq:pert_in_scalar}, the changes in its components are
\begin{equations}[deltascalar]
\delta g_{00} &= \frac{2\Omega^2a^2}{3}(2\delta\Sigma+\delta\Delta)+2\Omega^2Ha\partial_0\delta\Xi_0 \eqend{,} \\
\delta g_{0i} &= \Omega^2\partial_i\left(\partial_0\delta\Xi-2Ha\delta\Xi+Ha\delta\Xi_0\right) \eqend{,} \\
\delta g_{ij} &= \frac{2\Omega^2a^2}{3}\delta_{ij}(\delta\Sigma-\delta\Delta-3H^2\delta\Xi_0)+2\Omega^2\partial_i\partial_j\delta\Xi \eqend{.}
\end{equations}
Comparing \eqref{lie} with \eqref{deltascalar} and equating terms with equal numbers of spatial derivatives, after some algebra we arrive at
\begin{equations}
\delta\Sigma &= 0 \eqend{,} \\
\delta\Delta &= 3G(y)\hat\xi^y(x^\mu) \eqend{,} \\
\delta\Xi &= \epsilon-F(y)\hat\xi^y(x^\mu) \eqend{,} \\
\delta\Xi_0 &= -\frac{a}{H}\epsilon^0-\frac{F(y)}{aH}\partial_0\hat\xi^y(x^\mu) \eqend{,}
\end{equations}
where $G(y)=H^2 F(y) +\ell^{-1}\sqrt{1+H^2\ell^2}$.
Note that here we allow for the possibility of performing gauge transformations in the directions parallel to the brane, encoded in the functions $\epsilon^0(x^\mu)$ and $\epsilon(x^\mu)$.

We now determine the brane-bending function $\hat\xi^y(x^\mu)$ that removes the explicit positive powers of the holographic coordinate from the scalar modes through order $H^2$. We consider a pure brane-bending transformation by setting the independent tangential gauge functions to zero, $\epsilon=0$ and $\epsilon^0=0$. The transformations obtained above then become
\begin{equation}
\delta\Sigma=0 \eqend{,} \quad \delta\Delta=3G(y)\hat\xi^y(x^\mu) \eqend{,} \quad \delta\Xi=-F(y)\hat\xi^y(x^\mu) \eqend{,} \quad \delta\Xi_0=-\frac{F(y)}{aH}\partial_0\hat\xi^y(x^\mu) \eqend{.}
\end{equation}
For the static point-particle perturbation, we take $\hat\xi^y(x^\mu)=\hat\xi^y(\hat r)$, where $\hat{r}=ar$. Since $\partial_0\hat\xi^y(\hat r)=Ha\hat r\partial_{\hat r}\hat\xi^y(\hat r)$, the transformation of $\Xi_0$ becomes
\begin{equation}
\delta\Xi_0=-F(y)\hat r\partial_{\hat r}\hat\xi^y(\hat r) \eqend{.}
\end{equation}
Introducing $\zeta=\mathe^{y/\ell}$ and using the spatial Fourier identity $\hat r\partial_{\hat r}\to-(3+\vec{p}\partial_\vec{p})$, we obtain
\begin{equation}
\delta\widetilde\Sigma=0 \eqend{,} \quad \delta\widetilde\Delta=3G(y)\tilde\xi^y(\vec{p}) \eqend{,} \quad \delta\widetilde\Xi=-F(\zeta)\tilde\xi^y(\vec{p}) \eqend{,} \quad \delta\widetilde\Xi_0=F(\zeta)(3+\vec{p}\partial_\vec{p})\tilde\xi^y(\vec{p}) \eqend{.}
\end{equation}
The integral calculated above, together with the expansion of the exact derivative of the conformal factor, gives
\begin{equation}
F(\zeta)=\frac{\ell}{2}(\zeta^2-1)+\frac{H^2\ell^3}{8}(\zeta^2-1)^2 + \bigo{H^4} \eqend{,} \quad G(\zeta)=\frac{1}{\ell}+\frac{H^2\ell}{2}\zeta^2 + \bigo{H^4} \eqend{.}
\end{equation}
We now expand the brane-bending function as $\tilde\xi^y(\hat r)=\tilde\xi^{y(0)}(\vec{p})+H^2\tilde\xi^{y(1)}(\vec{p}) + \bigo{H^4}$. Substituting this expansion into the gauge transformations, we obtain at order $H^0$
\begin{equation}
\begin{aligned} \delta\widetilde\Sigma^{(0)}&=0,\qquad \delta\widetilde\Delta^{(0)}=\frac{3}{\ell}\tilde\xi^{y(0)}(\vec{p}),\\ \delta\widetilde\Xi^{(0)}&=-\frac{\ell}{2}(\zeta^2-1)\tilde\xi^{y(0)}(\vec{p}),\qquad \delta\widetilde\Xi_0^{(0)}=\frac{\ell}{2}(\zeta^2-1)(3+\vec{p}\partial_\vec{p})\tilde\xi^{y(0)}(\vec{p}). \end{aligned}
\end{equation}
At order $H^2$, the changes are
\begin{equations}
\delta\widetilde\Sigma^{(1)} &= 0 \eqend{,} \\
\delta\widetilde\Delta^{(1)} &= \frac{3}{\ell}\tilde\xi^{y(1)}(\vec{p})+\frac{3\ell}{2}\zeta^2\tilde\xi^{y(0)}(\vec{p}) \eqend{,} \\
\delta\widetilde\Xi^{(1)} &= -\frac{\ell}{2}(\zeta^2-1)\tilde\xi^{y(1)}(\vec{p})-\frac{\ell^3}{8}(\zeta^2-1)^2\tilde\xi^{y(0)}(\vec{p}) \eqend{,} \\
\delta\widetilde\Xi_0^{(1)} &= \frac{\ell}{2}(\zeta^2-1)(3+\vec{p}\partial_\vec{p})\tilde\xi^{y(1)}(p)+\frac{\ell^3}{8}(\zeta^2-1)^2(3+\vec{p}\partial_\vec{p})\tilde\xi^{y(0)}(\vec{p}) \eqend{.}
\end{equations}
We compare these expressions with the scalar-mode solutions \eqref{eq:tildesigma0_sol}, \eqref{eq:tildesigma1_sol}, \eqref{eq:tildedelta0_sol}, \eqref{eq:tildedelta1_sol}, \eqref{eq:tildexi0_sol}, \eqref{eq:tildexi1_sol}, \eqref{eq:utbC2} and \eqref{eq:d2}. The relevant explicit polynomial contributions are
\begin{equations}
\widetilde\Sigma_{\mathrm{(pol)}}^{(0)} &= \widetilde\Sigma_{\mathrm{(pol)}}^{(1)}=0 \eqend{,} \\
\widetilde\Delta_{\mathrm{(pol)}}^{(0)} &= f_3(\vec{p}) \eqend{,}
\\
\widetilde\Xi_{\mathrm{(pol)}}^{(0)} &= \frac{2\pi G_{(5)}\ell m}{3\vec{p}^2}\zeta^2 \eqend{,} \\
\widetilde\Xi_{0\mathrm{(pol)}}^{(0)} &= -\frac{2\pi G_{(5)}\ell m}{3\vec{p}^2}\zeta^2 \eqend{,} \\
\widetilde\Delta_{\mathrm{(pol)}}^{(1)} &= f_7(\vec{p})-\frac{2\pi G_{(5)}\ell m}{\vec{p}^2}\zeta^2 \eqend{,}  \\
\widetilde\Xi_{\mathrm{(pol)}}^{(1)} &= \left(\frac{4\pi G_{(5)}\ell m}{\vec{p}^4}-\frac{\pi G_{(5)}\ell^3m}{3\vec{p}^2}\right)\zeta^2+\frac{\pi G_{(5)}\ell^3m}{6\vec{p}^2}\zeta^4 \eqend{,} \\
\widetilde\Xi_{0\mathrm{(pol)}}^{(1)} &= \left(\frac{4\pi G_{(5)}\ell m}{\vec{p}^4}+\frac{\pi G_{(5)}\ell^3m}{3\vec{p}^2}\right)\zeta^2-\frac{\pi G_{(5)}\ell^3m}{6\vec{p}^2}\zeta^4 \eqend{.}
\end{equations}
At order $H^0$, cancellation of the coefficient of $\zeta^2$ in $\widetilde\Xi^{(0)}+\delta\widetilde\Xi^{(0)}$ requires
\begin{equation}
\tilde\xi^{y(0)}(\vec{p})=\frac{4\pi G_{(5)}m}{3\vec{p}^2}=-\frac{\ell}{3}f_3(\vec{p}) \eqend{.}
\end{equation}
At order $H^2$, the coefficient of $\zeta^4$ in $\widetilde\Xi^{(1)}+\delta\widetilde\Xi^{(1)}$ vanishes automatically for this choice.
The coefficient of $\zeta^2$ fixes the next-order part of the brane-bending function:
\begin{equation}
\tilde\xi^{y(1)}(\vec{p})=\frac{8\pi G_{(5)}m}{\vec{p}^4}=-\frac{\ell}{3}f_7(\vec{p}) \eqend{.}
\end{equation}
Thus, the required brane-bending function is
\begin{equation}
\tilde\xi^y(\vec{p}) = -\frac{\ell}{3}\left[f_3(\vec{p})+H^2f_7(\vec{p})\right] + \bigo{H^4} = \frac{4\pi G_{(5)}m}{3\vec{p}^2}+H^2\frac{8\pi G_{(5)}m}{\vec{p}^4} + \bigo{H^4} \eqend{.}
\end{equation}
It can be checked that this expression satisfies Eq. \eqref{eq:branebending}.
We verified that the same choice removes not only the positive powers of $\zeta$, but also the $\zeta$-independent integration functions in $\widetilde\Delta$, at both orders of $H$.
The explicit terms proportional to $\zeta^2$ and $\zeta^4$ in the scalar modes and the $\zeta$-independent contribution to $\widetilde\Delta$ are therefore pure gauge contributions and can be eliminated by the brane bending transformation introduced above, up to and including order $H^2$.
The remaining $\zeta$-independent contributions to $\widetilde\Xi$ and $\widetilde\Xi_0$ can, in principle, be removed by an appropriate choice of the residual four dimensional scalar gauge transformations, without introducing any additional brane bending.

\section{Fourier transforms}
\label{app:fourier}

For a general complex power of the absolute value $\abs{\vec{p}}$, the Fourier transform is known exactly~\cite{gelfandshilov1}:
\begin{equation}
\int \mathe^{\mathi \vec{p} \vec{x}} \abs{\vec{p}}^\alpha \frac{\total^3 p}{(2\pi)^3} = \frac{2^\alpha \Gamma\left( \frac{3+\alpha}{2} \right)}{\pi^\frac{3}{2} \Gamma\left( - \frac{\alpha}{2} \right)} \abs{\vec{x}}^{-\alpha-3} \eqend{,}
\end{equation}
which is valid for $-3 < \Re \alpha < 0$. Setting $\alpha = -2$, we obtain
\begin{equation}
\int \frac{1}{\vec{p}^2} \mathe^{\mathi \vec{p} \hat{\vec{x}}} \frac{\total^3 p}{(2\pi)^3} = \frac{1}{4 \pi \hat{r}} \eqend{,}
\end{equation}
while taking the difference between $\alpha = -2+\epsilon$ and $\alpha = -2$ gives
\begin{equation}
\int \frac{\ln \abs{\vec{p}}}{\vec{p}^2} \mathe^{\mathi \vec{p} \hat{\vec{x}}} \frac{\total^3 p}{(2\pi)^3} = \lim_{\epsilon \to 0} \int \frac{\abs{\vec{p}}^\epsilon - 1}{\epsilon \vec{p}^2} \mathe^{\mathi \vec{p} \hat{\vec{x}}} \frac{\total^3 p}{(2\pi)^3} = - \frac{\gamma + \ln \hat{r}}{4 \pi \hat{r}} \eqend{.}
\end{equation}
Following from this we also have
\begin{equation}
\int \ln \abs{\vec{p}} \mathe^{\mathi \vec{p} \hat{\vec{x}}} \frac{\total^3 p}{(2\pi)^3} = - \hat{\laplace} \int \frac{\ln \abs{\vec{p}}}{\vec{p}^2} \mathe^{\mathi \vec{p} \hat{\vec{x}}} \frac{\total^3 p}{(2\pi)^3} = \hat{\laplace} \left( \frac{\gamma + \ln \hat{r}}{4 \pi \hat{r}} \right) = - \frac{1}{4 \pi \hat{r}^3} \quad (\hat{r} > 0) \eqend{,}
\end{equation}
and of course the well-known
\begin{equation}
\int \mathe^{\mathi \vec{p} \hat{\vec{x}}} \frac{\total^3 p}{(2\pi)^3} = \delta^3(\hat{\vec{x}})
\end{equation}
arises for $\alpha = 0$.

\section{Flat-space limit of the CFT result in momentum space}
\label{app:flatcft}

Here we derive~\eqref{eq:flat_qft} from the results of~\cite{froebverdaguer2016}, whose notation we use in this appendix, with $\kappa^2 = 16 \pi G_\text{N}$. Setting $H = 0$ and $a = 1$ in their Eqs.~(4.14) and~(4.15), the quantum parts of the potentials satisfy
\begin{equations}
\laplace \Phi_\text{H}^\text{qu} &= - \frac{\beta}{6} \laplace^2 \Phi^\text{cl} + \frac{b}{3} \kappa^2 m \laplace I \eqend{,} \\
\laplace \bar{\Phi}_\text{A}^\text{qu} &= \frac{\beta}{6} \laplace^2 \Phi^\text{cl} + \frac{2 b}{3} \kappa^2 m \laplace I \eqend{,}
\end{equations}
where $\Phi^\text{cl} = \kappa^2 m/(16 \pi r)$, the full potentials are $\Phi^\text{cl} + \kappa^2 \Phi^\text{qu}$, and $\bar{\Phi}_\text{A} = - \Phi_\text{A}$ is the potential used in~\cite{froebverdaguer2016} (see footnote~\ref{bardeenpot}). In spatial Fourier space, $\tilde{\Phi}^\text{cl} = \kappa^2 m/(4 \vec{p}^2)$, and the non-local term is $\tilde{I} = \ln(\bar{\mu}/\abs{\vec{p}})$ [their Eq.~(C.9)]. Replacing $b \ln \bar{\mu} \to b \ln \mu + c(\mu)$ [their Eq.~(2.28)], we obtain
\begin{equations}
\tilde{\Phi}_\text{H} &= \frac{4 \pi G_\text{N} m}{\vec{p}^2} \left[ 1 + 64 \pi \ell_\text{Pl}^2 \vec{p}^2 \left( \frac{\beta}{24} + \frac{1}{3} \left( c(\mu) - b \ln \frac{\abs{\vec{p}}}{\mu} \right) \right) \right] \eqend{,} \\
\tilde{\Phi}_\text{A} &= - \frac{4 \pi G_\text{N} m}{\vec{p}^2} \left[ 1 + 64 \pi \ell_\text{Pl}^2 \vec{p}^2 \left( - \frac{\beta}{24} + \frac{2}{3} \left( c(\mu) - b \ln \frac{\abs{\vec{p}}}{\mu} \right) \right) \right] \eqend{.}
\end{equations}
Inverting~\eqref{BardeenAH}, we have $\Sigma = \Phi_\text{H} - \Phi_\text{A}$ and $\Delta = - \Phi_\text{A} - 2 \Phi_\text{H}$, which gives~\eqref{eq:flat_qft}. In position space, $\ln \abs{\vec{p}}$ gives $- 1/(4 \pi \hat{r}^3)$ for $\hat{r} > 0$ (Appendix~\ref{app:fourier}), and one recovers the flat-space limit of~\eqref{eq:result_sigmadelta_qft}.

\bibliography{literature}
\label{refs}

\end{document}